\documentclass[11pt,a4paper]{article}

\usepackage{amsmath}
\usepackage{graphicx}
\usepackage{amsthm}
\usepackage{mathtools}
\usepackage{amssymb}
\usepackage[english]{babel}
\usepackage[colorlinks=true, allcolors=blue, hypertexnames=false]{hyperref}
\usepackage{thmtools}
\usepackage{cleveref}
\usepackage{tikz}
\usetikzlibrary{arrows.meta}
\usepackage{xspace}
\usepackage{standalone}
\usepackage{todonotes}
\usepackage{complexity}
\usepackage[margin=1in]{geometry}\usepackage{mathtools}
\newtheorem{theorem}{Theorem}
\newtheorem{lemma}{Lemma}[section]
\newtheorem{conjecture}[lemma]{Conjecture}
\theoremstyle{definition}
\Crefname{assumption}{Assumption}{Assumptions}

\newtheorem{definition}[lemma]{Definition}
\newtheorem{corollary}[lemma]{Corollary}
\newtheorem{invariant}{Invariant}
\Crefname{invariant}{Invariant}{Invariants}
\crefname{inequality}{inequality}{inequalities}
\Crefname{inequality}{Inequality}{Inequalities}

\let\vec\mathbf
\newcommand{\RR}{\ensuremath{\mathbb{R}}}
\let\latexinput\input
\renewcommand{\input}{\ensuremath{\mathit{in}}\xspace}
\newcommand{\includetikzfigure}[1]{
    \begingroup
    \let\input\latexinput
    \includestandalone[mode=tex]{figures/#1}
    \endgroup
}
\newcommand{\out}{\ensuremath{\mathit{out}}}
\newcommand{\aux}{\ensuremath{\mathit{aux}}}
\newcommand{\pin}{\ensuremath{p_{\input}}}
\newcommand{\pout}{\ensuremath{p_{\out}}}
\newcommand{\paux}{\ensuremath{p_{\mathit{aux}}}}
\newcommand{\zin}{\ensuremath{z_{\input}}}
\newcommand{\zout}{\ensuremath{z_{\out}}}
\newcommand{\inv}{\ensuremath{\mathit{inv}}}
\newcommand{\unamp}{\ensuremath{\mathit{unamp}}}

\newcommand{\PureCircuit}{\textsc{Pure-Circuit}\xspace}
\newcommand{\deltaPureCircuit}{$\delta$-\PureCircuit}
\renewcommand{\epsilon}{\varepsilon}

\newcommand{\Uopt}{U_{\mathit{opt}}}
\newcommand{\dm}{\delta_{\mathfrak{m}}}
\newcommand{\dc}{\delta_{\mathfrak{c}}}

\newcommand{\pp}{\vec{p}}
\newcommand{\xx}{\vec{x}}

\newcommand{\FF}{{28 D_\varepsilon \dm K_\varepsilon a}/{\dc}}

\DeclarePairedDelimiter\abs{\lvert}{\rvert}

\DeclarePairedDelimiter{\ceil}{\lceil}{\rceil}

\def\cls/{\textup{\textsf{CLS}}}

\author{
  \begin{tabular}{c}
    \textbf{Paul W. Goldberg}\\
  \small{University of Oxford}\\
  \href{mailto:paul.goldberg@cs.ox.ac.uk}
  {\small{\texttt{paul.goldberg@cs.ox.ac.uk}}}
  \end{tabular}
  \and
  \begin{tabular}{c}
    \textbf{Alexandros Hollender}\\
    \small{Technical University of Munich}\\
    \href{mailto:alexandros.hollender@tum.de}
    {\small{\texttt{alexandros.hollender@tum.de}}}
  \end{tabular}
  \and 
  \begin{tabular}{c}
    \textbf{Giannis Tyrovolas}\\
  \small{University of Oxford}\\
  \href{mailto:giannis.tyrovolas@cs.ox.ac.uk}
  {\small{\texttt{giannis.tyrovolas@cs.ox.ac.uk}}}
  \end{tabular}
}

\title{Strengthening the Constant Inapproximability of Fisher Markets}
\date{}
\begin{document}

\maketitle
\thispagestyle{empty}
\begin{abstract}
    We study the computational complexity of computing approximate competitive equilibria for Fisher markets. Fisher markets are a classical economic model for the allocation of divisible resources. Given the utilities of agents, we seek prices for goods such that supply meets demand, i.e., a competitive equilibrium (CE).
    Remarkably, CEs always exist even under very mild assumptions on the utilities of agents.
    However, computing such equilibria is intractable, even under restricted valuations and when searching for approximate equilibria.
    
    We extend these hardness results.
    We study $(\varepsilon, \delta)$-CEs where supply may differ from demand by at most $\varepsilon$ and buyers purchase a $(1 -\delta)$-favourite bundle.
    Even if agents have equal budgets and separable linear capped valuations---a meaningful restriction on the separable piecewise linear concave (SPLC) valuations---we show that for every $\varepsilon < 1/3$, computing an $(\varepsilon,0)$-CE is \PPAD{}-hard.
    Assuming the recently proven PCP-for-\PPAD{} conjecture, we further show that for every $\varepsilon < 1/3$ there exists a constant $\dm >0$ such that computing an $(\varepsilon, \dm)$-CE is \PPAD-hard.
    This is an improvement over the results of Deligkas et al.~(2026) that require $\varepsilon < 1/9$.
\end{abstract}

\vfill

{\small
\paragraph{\bf AI usage disclosure.} The results presented in this paper were obtained by the authors without the use of any AI tools. The paper was written by the authors, with AI used only for copy-editing and figures.
}

\newpage

\setcounter{page}{1}

\section{Introduction}

In the late 19\textsuperscript{th} century, the classical economic model of Fisher markets was introduced \cite{walras,fisherMarkets}.
In such markets, there are $n$ agents and $m$ \emph{divisible} goods.
Each agent is endowed with a budget and holds a personal utility function.
When the market assigns prices to each good, each agent demands a bundle that maximises their utility subject to budget constraints.
At a \emph{competitive equilibrium} (CE), the demand for each good matches its supply.
Under very general assumptions on the utility functions, it was shown that competitive equilibria exist for all Fisher markets \cite{arrow2024existence}.

Given the guarantee of existence, it is natural to study the computational complexity of computing such an equilibrium.
Assuming that all utilities are linear, we can compute a competitive equilibrium in polynomial time using the celebrated Eisenberg-Gale program \cite{eisenberg1959consensus,jain2007polynomial} or some specialised combinatorial algorithms~\cite{Devanur2008-market_equilibrium,orlin2010improved}.
However, if we allow agents to hold utilities which are slightly more general than linear, computational intractability ensues.
If we consider separable piecewise linear concave (SPLC) utilities, then computing an exact equilibrium is \PPAD-complete \cite{10.1007/978-3-642-10631-6_66, 10.1145/1970392.1970394}.
One relaxation of the CE is to consider $\varepsilon$-CEs, where we allow supply to be differ from demand by $\varepsilon$ units.
Intractability is maintained even if $\varepsilon$ is inversely polynomial in the size of the instance \cite{10.1007/978-3-642-10631-6_66, 10.1145/1970392.1970394}.
This model has received renewed interest, and it was shown that for any $\varepsilon < 1/9$ computing a $\varepsilon$-CE is \PPAD-hard \cite{constantFisher, deligkas2026fisher}.
A second way to relax the CE model is to allow agents to purchase a bundle that achieves a $(1-\delta)$ fraction of their optimal utility.
We denote as $(\varepsilon, \delta)$-CE, the CE relaxation where goods clear $\varepsilon$-approximately and agents purchase a bundle that is $(1-\delta)$-optimal.
Even under this relaxation, \cite{deligkas2026fisher} show that for all $\varepsilon < 1/9$ there exists a constant $\dm >0$ such that computing an $(\varepsilon,\dm)$-CE is \PPAD-hard if and only if the PCP for \PPAD{} conjecture holds \cite{babichenko2016can}.
A recent preprint by OpenAI~\cite{OAI:The-PCP-for-PPAD-conjecture-a-quasilinear-reduction-September-25-2026} presents a proof of this conjecture. Assuming its correctness, this would make the hardness results of \cite{deligkas2026fisher} unconditionally true.

\subsection{Our contribution}

We show that for all $\varepsilon < 1/3$, computing an $(\varepsilon, 0)$-CE is \PPAD{}-hard.
Assuming the PCP for \PPAD{} conjecture, we further show that for all $\varepsilon <1/3$ there exists a constant $\dm >0$ such that computing an $(\varepsilon, \dm)$-CE is \PPAD-hard.
This result holds even if the utility functions of all agents come from a very constrained family of SPLC utilities---separable linear capped---and the budgets of all agents are equal.
Given the existing \PPAD-membership results, this makes the problem \PPAD-complete.

Our key technical contribution with respect to the work of~\cite{deligkas2026fisher} is the AMPLIFY gadget.
The AMPLIFY gadget is parametrised by an input and an output good.
We can define the AMPLIFY gadget for thresholds $L$ and $H$ with $L < H$ and any constant fraction $\gamma \in (L/H, 1)$.
The gadget ensures that, at an equilibrium, if the price of the input good is at most $L$, then the price of the output good will also be at most $L$.
Further, if the price of the input good is at least $\gamma H$, then the price of the output good is at least $H$.
This is a particularly powerful gadget, as a small difference in the price of the input good can be magnified to a large difference in the price of the output good.
We use the AMPLIFY gate to improve on the reduction of~\cite{deligkas2026fisher} and show hardness for $\varepsilon < 1/3$.

Both our reduction and the reduction of~\cite{deligkas2026fisher} only constructs one type of agent, an \emph{inverter}.
An inverter is parametrised by an input and an output good.
The key guarantee of an inverter is that if the input price is low, then the output price is high and vice versa.
However, this argument requires that $\varepsilon < 1/3$.
Pushing past the $1/3$ threshold would require a substantially new idea.

\subsection{Further related work}

Arrow and Debreu~\cite{arrow2024existence} established the existence of a competitive equilibrium in a very general market model that contains Fisher markets as a special case. Although their existence result requires some form of non-satiation of the utility functions, this is in fact not necessary to guarantee existence of an equilibrium for the special case of Fisher markets~\cite{garg2022approximating}. In any case, the hard instances we construct will satisfy non-satiation.

As already mentioned above, for linear utilities a competitive equilibrium can be found in polynomial time. Indeed, since the problem can be formulated using the Eisenberg-Gale convex program~\cite{eisenberg1959consensus}, an approximate equilibrium can be computed efficiently. The first polynomial-time algorithm for computing an exact equilibrium was a combinatorial algorithm obtained by Devanur et al.~\cite{Devanur2008-market_equilibrium}. Subsequently, Jain~\cite{jain2007polynomial} showed that the Eisenberg-Gale convex program can also be solved exactly in polynomial time. Further works~\cite{orlin2010improved,vegh2012strongly} provided strongly polynomial-time algorithms. The Eisenberg-Gale program also yields polynomial-time approximation algorithms for settings beyond linear utilities, in particular for CES and Leontief utilities.

For Fisher markets with SPLC utilities the problem is \PPAD-complete in general, but can be solved efficiently if the number of goods or the number of buyers is constant~\cite{devanur2008market}. For an arbitrary number of goods and buyers, it is currently not known how to efficiently compute even an $(\varepsilon, 0)$-CE for any constant $\varepsilon < 1$. If we instead relax the optimal bundles condition, then a $(0,1/2)$-CE, i.e., a solution where the market perfectly clears and every agent buys a $1/2$-optimal bundle, can be computed in polynomial time~\cite{GargTV26}.

In Fisher markets with chores, instead of goods, finding an exact equilibrium is computationally intractable, namely \cls/-complete, even for linear utilities~\cite{LiuMTYZ26-linear-chores,KroerMN26-chores}.

The \PureCircuit problem was introduced to prove stronger inapproximability results for some equilibrium problems~\cite{deligkas2022pure}. Since then, it has been used to establish \PPAD-hardness of various problems, including: clearing in financial networks~\cite{IoannidisKV26-clearing,DohnHK26-clearing}, equilibria in auctions~\cite{FilosRatsikasGHK26-discrete-FPA,ChenL26-pacing}, stochastic games~\cite{HansenN26-stochastic,FarinaKPP26-markov-CCE}, and min-max optimization~\cite{BernasconiC26-min-max}.

The PCP for \PPAD{} conjecture was first introduced by Babichenko et al.~\cite{babichenko2016can}. Although the main reason for its introduction was the fact that it implies hardness of approximation for bimatrix games, such a hardness result was eventually obtained without assuming the conjecture~\cite{Rubinstein16-two-player}. The conjecture has however been useful to show conditional hardness of approximation for various other equilibrium problems~\cite{park2023multi,daskalakis2023complexity,BravermanLXZ26-hylland-PCP,FarinaKPP26-markov-CCE}, and was shown to be necessary to prove hardness of Fisher markets with approximately optimal bundles~\cite{deligkas2026fisher}. As already mentioned above, recently OpenAI~\cite{OAI:The-PCP-for-PPAD-conjecture-a-quasilinear-reduction-September-25-2026} released a preprint with a claimed proof of the PCP for \PPAD{} conjecture.

\section{Preliminaries}

We show computational hardness of computing competitive equilibria (CE) in Fisher markets of goods.
We present the definition of a Fisher market and the computational problem which we reduce to: \PureCircuit{}.

\subsection{Fisher markets}

A Fisher market is a classical economic model for the allocation of divisible goods. An instance comprises of $n$ buyers and $m$ \emph{divisible} goods. 
Every buyer $i$ has a personal valuation function $u_i$, which maps bundles of items to utilities.
They also have a personalised budget $B_i$.
Formally:
\begin{definition}[Fisher market]
A \emph{Fisher market} is a tuple $(n, m, (B_i)_{i\in [n]}, (u_i)_{i \in [n]})$. Where:
\begin{itemize}
    \item The number of buyers is $n$ and the set of buyers is $[n]$.
    \item The number of goods is $m$ and the set of goods is $[m]$.
    \item For each agent $i \in [n]$, $B_i$ is a positive real number representing budget of the $i$\textsuperscript{th} agent.
    \item For each agent $i\in [n]$, the function $u_i \colon [0, \infty)^m \rightarrow [0, \infty)$ is agent $i$'s valuation function.
\end{itemize}
\end{definition}

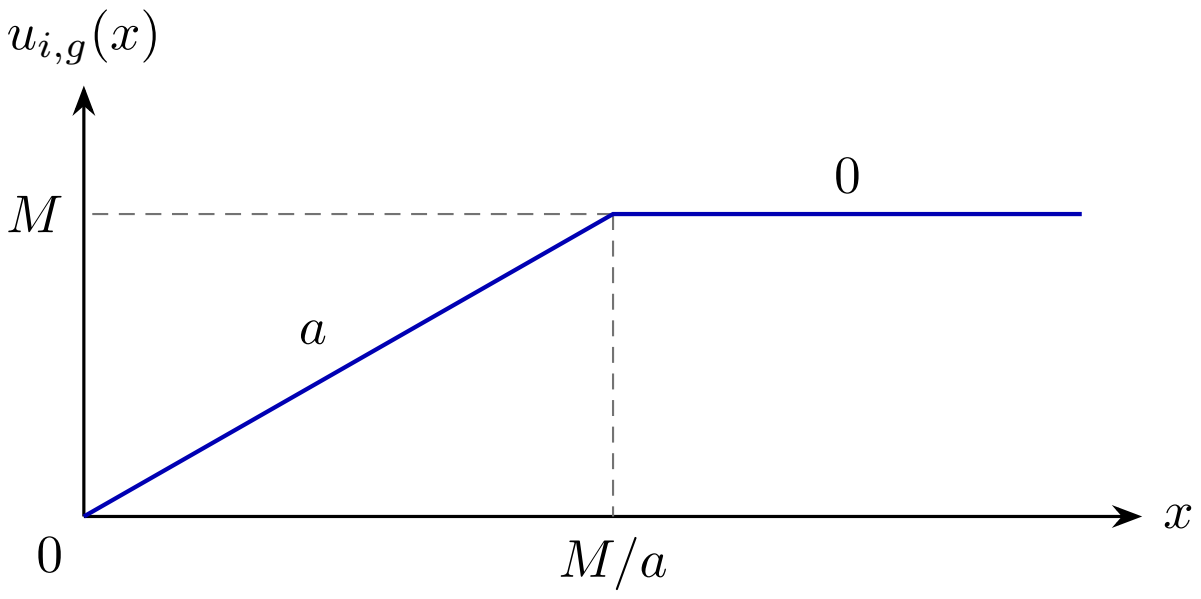
\begin{figure}[!t]
    \centering
    \begin{tikzpicture}[
  >={Stealth[length=2mm]},
  semithick,
  guide/.style={densely dashed, black!55, thin},
    utility/.style={blue!70!black, thick},
    font=\small
]
  \coordinate (origin) at (0,0);
  \coordinate (cap) at (3.5,2);

  \draw[->] (origin) -- (7,0) node[right] {$x$};
  \draw[->] (origin) -- (0,2.85) node[above] {$u_{i,g}(x)$};
  \node[below left] at (origin) {$0$};

  \draw[guide] (cap) -- (cap |- origin) node[below,text=black] {$M/a$};
  \draw[guide] (cap) -- (origin |- cap) node[left,text=black] {$M$};
  \draw[utility] (origin) -- node[midway,above left, black] {$a$} (cap)
    -- node[midway,above,black] { $0$} (6.6,2);
\end{tikzpicture}
    \caption{A linear capped utility $u_{i,g}$ with $u_{i,g}(x)=\min(ax,M)$. The number above each segment is the slope of that segment.}
    \label{fig:linear-capped-utility}
\end{figure}

As the items we consider are goods, it is standard to require that the utility functions $u_i$ are \emph{monotone}.
We study markets where the utility functions of the agents are significantly constrained.
The utilities of all agents will be \emph{additively separable} and for each good linear capped.
Formally:

\begin{definition}
    A utility function $u_i \colon [0, \infty)^m \rightarrow [0, \infty)$ is separable linear capped if:
    \begin{itemize}
        \item It is additively separable. That is, for all $g \in G$, there exist $u_{i,g} \colon [0, \infty) \rightarrow [0, \infty)$, such that, for all $\vec{x} \in [0, \infty) ^G$, $u_i(\vec{x}) = \sum_{g \in G}u_{i, g}(x_g)$.
        \item For all $g \in G$, $u_{i, g}$ is linear or there exist positive $a$ and $M$ such that $u_{i, g}(x) = \min(ax, M)$.
        Such a function is illustrated in \Cref{fig:linear-capped-utility}.
    \end{itemize}
\end{definition}
A separable linear capped utility is in particular an separable piecewise linear concave utility (SPLC) and so in particular concave.

In a Fisher market, we can assume that there is exactly 1 unit of each good available in the market.
If a market with utilities $u$ had $d$ units of good $g$ available instead, we could construct a new market with utilities $u'$ where we normalise utilities such that $u_{i,g}'(x) = u_{i,g}(dx)$.
We now define an allocation.

\begin{definition}
    An \emph{allocation} is a vector $\vec{x} = (x_{i,g})_{i\in[n],g\in[m]}$ with $x_{i,g}\in\RR_{\geq 0}$. An allocation \emph{$\varepsilon$-clears} a market if for all goods $g \in G$, $\sum_{i \in A} x_{i,g} \in [1 -\varepsilon, 1 + \varepsilon]$.
\end{definition}

At a competitive equilibrium there is a price $p_g$ assigned to each good $g$.
Given a price vector $\pp$, each agent demands an allocation that maximises her utility given the prices and her budget. Let $X_i$ be the set of feasible allocations for agent $i$, that is $X_i = \{\vec{x}_i \mid \vec{x}_i^\top\pp \leq B_i, \vec{x}_i \in \RR_{\geq 0}^m\}$.
Let $\Uopt^i$ be the maximum utility of a feasible allocation for agent $i$, that is $\Uopt^i = \sup(\{u_i(\xx_i) \mid \xx_i \in X_i\})$.We denote the demand set of agent $i$ at prices $\pp$ as $D_i(\pp)$, with:

\begin{equation*}
    D_i(\pp) = \{\vec{x}_i \mid \vec{x}_i \in X_i \text{ and } u_i(\vec{x}_i) = \Uopt^i\}\footnote{Notice that the demand set may be empty if an agent's utility is unbounded.}.
\end{equation*}
We can now define the key solution concept that we study.

\begin{definition}
    An \emph{exact competitive equilibrium} (CE), is a pair $(\vec{x}^*, \vec{p}^*)$ of an allocation $\vec{x}^* \in \RR^{n\times m}_{\geq 0}$ and of prices $\vec{p}^* \in \RR_{\geq0}^{m}$, such that:
    \begin{itemize}
        \item The market clears exactly: $\forall j \in [m], \sum_{i = 1}^{n} x_{ij}^* = 1$.
        \item Every agent is assigned an optimal bundle given budget constraints: $\vec{x}_i^* \in D_i(\pp^*)$.
    \end{itemize}
\end{definition}

We can relax this definition in two ways. One is to allow the market to clear approximately and the other is to allow agents to select an approximately optimal bundle. 
For prices $\pp$ and $\delta \geq 0$, let the $\delta$-approximate demand set of agent $i$ be $D_i^\delta(\pp)$ and given by:
\begin{equation*}
    D_i^\delta(\pp) = \{\vec{x}_i \mid \vec{x}_i \in X_i \text{ and } u_i(\vec{x}_i) \geq (1-\delta)\Uopt^i\}.
\end{equation*}
Then, we can define an $(\varepsilon, \delta)$-approximate equilibrium.

\begin{definition}
    An $(\varepsilon,\delta)$-\emph{competitive equilibrium} ($(\varepsilon, \delta)$-CE), is a pair $(\vec{x}^*, \vec{p}^*)$ of an allocation $\vec{x}^* \in \RR^{n\times m}_{\geq 0}$ and prices $\vec{p}^* \in \RR_{\geq0}^{m}$, such that:
    \begin{itemize}
        \item The market $\varepsilon$-clears: $\forall j \in [m], \sum_{i = 1}^{n} x_{ij}^* \in [1- \varepsilon, 1 + \varepsilon]$.
        \item Every agent is assigned a $\delta$-optimal bundle given budget constraints: $\vec{x}_i^* \in D_i^\delta(\pp^*)$.
    \end{itemize}
    Notice, that as a special case, a $(0,0)$-competitive equilibrium is an exact competitive equilibrium.
\end{definition}

\subsection{\PureCircuit{}}

We will show that in a Fisher market with goods, it is \PPAD-hard to compute an $(\varepsilon,0)$-CE for all $\varepsilon < 1/3$.
To do so, we will reduce from \PureCircuit \cite{deligkas2022pure}.
An instance of \PureCircuit is a set of variables $V$ and gate constraints $G$. The input(s) and output(s) of each gate constraint are distinct variables in $V$. There are two types of gates: NAND$(\input{}_1, \input{}_2, \out)$ and PURIFY$(\input{}, \out_1, \out_2)$.
We will refer to the $\input, \input{}_1, \input{}_2$ variables as input(s) of their respective gates and of the $\out, \out_1, \out_2$ variables as the output(s) of the gates.

A solution to a \PureCircuit{} instance is an assignment $\vec{x} : V \rightarrow \{0, \bot, 1\}$ that satisfies all gate constraints $g \in G$.
Each gate imposes a different constraint:

\begin{itemize}
    \item A NAND$(\input{}_1, \input{}_2, \out)$ constraint imposes: 
    \begin{align*}
        (\vec{x}(\input{}_1) = 0) \lor (\vec{x}(\input{}_2) = 0) &\Rightarrow \vec{x}(\out{}) = 1, \\
        (\vec{x}(\input{}_1) = 1) \land (\vec{x}(\input{}_2) = 1) &\Rightarrow \vec{x}(\out{}) = 0.
    \end{align*}
    \item A PURIFY$(\input{}, \out_1, \out_2)$ constraint imposes:
   \begin{align*}
        &\vec{x}(\input{}) = 0 \Rightarrow (\vec{x}(\out{}_1) = 0) \land (\vec{x}(\out{}_2) = 0), \\
        &\vec{x}(\input{}) = \bot \Rightarrow (\vec{x}(\out{}_1) \neq \bot) \lor (\vec{x}(\out{}_2) \neq \bot), \\        
        &\vec{x}(\input{}) = 1 \Rightarrow (\vec{x}(\out{}_1) = 1) \land (\vec{x}(\out{}_2) = 1).
    \end{align*}
\end{itemize}
We require that each variable be the output of exactly one gate and the input to exactly one gate.

\begin{definition}
    The \PureCircuit{} search problem is: given an instance $(V, G)$ of \PureCircuit, output an assignment $\vec{x} \colon V \rightarrow \{0, \bot, 1\}$ that satisfies all gate constraints $G$.
\end{definition}

\begin{theorem}[\cite{deligkas2022pure}]
    For every instance of the \PureCircuit{} problem there exists a satisfying assignment. Computing a satisfying assignment is \PPAD-complete, even if every variable is the input to exactly one gate.
\end{theorem}

Now that we have defined the \PureCircuit problem, we can define the \deltaPureCircuit problem. This is a relaxation of the \PureCircuit problem where only a $1-\delta$ fraction of the gates need to be satisfied.

\begin{definition}
    The \deltaPureCircuit{} search problem is: given an instance $(V, G)$ of \PureCircuit, output an assignment $\vec{x} \colon V \rightarrow\{0, \bot, 1\}$ such that at least a $1-\delta$ fraction of the gate constraints are satisfied.
\end{definition}

\begin{conjecture}[PCP conjecture for \PPAD{} \cite{deligkas2026fisher}]
    There exists a constant $\dc > 0$ such that the $\dc$-\PureCircuit problem is \PPAD-hard.
\end{conjecture}

An important technical result of \cite{deligkas2026fisher} is that this version of the PCP conjecture for \PPAD{} is equivalent to the original version introduced in \cite{babichenko2016can}.

\section{Statement of main result and proof overview}
\label{section:technical-section}
We will reduce from \PureCircuit.
In this reduction, given an instance of \PureCircuit, for each variable $x$ we introduce a good $g_x$.
The price of good $g_x$ encodes the value of variable $x$. We fix threshold numbers $L$ and $H$ with $0<L < H$.
Given a solution to the Fisher market instance, we determine the value of variable $x$ from the price of good $g_x$, $p_{g_x}$. If $p_{g_x} \leq L$ then $x = 0$, if $L<p_{g_x}<H$ then $x = \bot$ and if $H \leq p_{g_x}$, then $x = 1$.

Using this reduction we prove the key theorem of the paper.
\begin{restatable}{theorem}{mainTheorem}
    \label{theorem:ppad-hardness-of-approximate-ce}
    For all $\varepsilon < 1/3$, computing an $(\varepsilon,0)$-CE in a Fisher market is \PPAD-hard.
    Further, suppose that there is a $\dc > 0$ such that it is \PPAD{}-hard to solve $\dc$-\PureCircuit.
    Then, for all $\varepsilon < 1/3$, there is constant $\dm>0$ such that computing a $(\varepsilon, \dm)$-CE in a Fisher market is \PPAD-hard.
    These hardness results hold even if the utilities of all agents are separable linear capped.
\end{restatable}

The proof of the PCP for \PPAD{} conjecture by~\cite{OAI:The-PCP-for-PPAD-conjecture-a-quasilinear-reduction-September-25-2026} would make the second sentence of the theorem hold unconditionally.

In \Cref{section:inverter}, we introduce and analyse the key primitive of our reduction: the \emph{inverter}.
An inverter is an agent parametrised by one input good and one output good.
Under a few assumptions, she acts as a NOT gate: if the input price is at least $H$ the output price will be at most $L$ and vice versa.
We prove lemmas about the spend of an inverter at an equilibrium that apply in any instance that includes inverters.

In \Cref{section:invariants}, we describe some invariants that all of our constructions will satisfy.
These invariants are sufficient for us to establish the technical \Cref{lemma:generalised-upper-and-lower-bounds} that shows that inverters act as a NOT gate in a very general setting.

In \Cref{section:gates}, we describe the constructions of the NAND and PURIFY gates. Our key technical contribution is the AMPLIFY gate that allows us to amplify a small difference in the price of one good to a large difference in the price of another good.
We prove the correctness of the gates by repeatedly using \Cref{lemma:generalised-upper-and-lower-bounds}.

Our modular approach allows us to easily generalise our results in \Cref{section:CEEI}.
The constructions in \Cref{section:gates} constructs agents with distinct budgets.
However, we show that if an agent is split into multiple copies of agents with smaller budgets, then \Cref{lemma:generalised-upper-and-lower-bounds} still applies.
As such, we can prove \Cref{theorem:ppad-hardness-of-approximate-ce} even when restricting to cases where all agents have equal budgets.
This model is known as Competitive Equilibria with Equal Income (CEEI).

\section{The inverter}\label{section:inverter}

The fundamental primitive of this reduction is the inverter. An inverter is an agent in a Fisher market and is defined in relation to two of the goods in the market, an ``input good'' $\input$ and an ``output good'' $\out$.

\begin{figure}
    \label{fig:inverter}
    \centering
    \begin{tikzpicture}[
    >=Stealth,
    good/.style={
        draw, rounded corners=2pt,
        minimum width=1.8cm,
        minimum height=0.8cm
    },
    agent/.style={
        draw, circle,
        minimum size=1.5cm,
        align=center
    },
    utility/.style={blue!70!black, thick},
    font=\small
]

\begin{scope}[shift={(-5,-4)}]
    \draw[->] (0,0) -- (3.5,0)
        node[right] {$x$};
    \draw[->] (0,0) -- (0,2.5)
        node[above] {$u_{i,\mathit{in}}(x)$};

    \draw[densely dashed, gray]
        (0,1.8) node[left,black] {$at_i$}
        -- (1,1.8)
        -- (1,0) node[below,black] {$t_i$};

    \draw[utility]
        (0,0) -- (1,1.8) -- (3.3,1.8);

    \node[above left] at (0.5,0.9) {$a$};
    \node[above] at (2.2,1.8) {$0$};
\end{scope}

\begin{scope}[shift={(2,-4)}]
    \draw[->] (0,0) -- (3.5,0)
        node[right] {$x$};
    \draw[->] (0,0) -- (0,2.5)
        node[above] {$u_{i,\mathit{out}}(x)$};

    \draw[utility] (0,0) -- (2,2)
        node[midway,above left, black] {$1$};
\end{scope}

\end{tikzpicture}
    \caption{The utility functions of an inverter $i$ with input good $\input{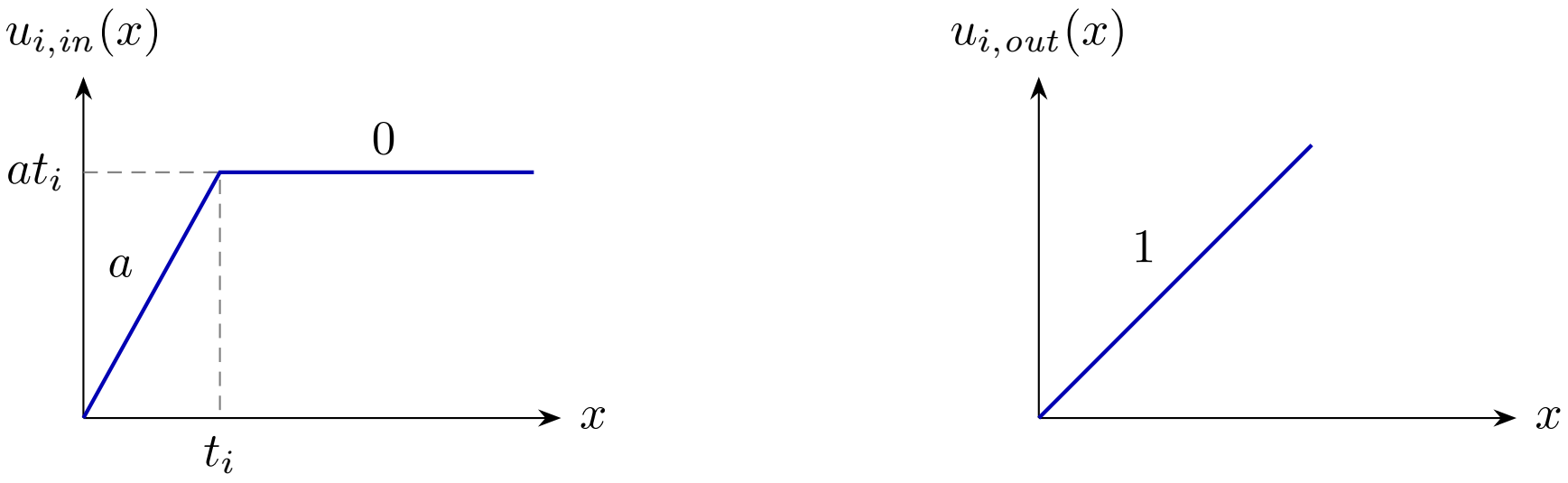}$, output good $\out$ and anti-endowment $t_i$.
    The number above each utility segment is the segment's slope.}
    \label{fig:placeholder}
\end{figure}
\begin{definition}
An \emph{inverter} $i$ is an agent in a Fisher market. Agent $i$ is defined with respect to: an input good $\input$, an output good $\out$, an ``anti-endowment'' $t_i$, and budget $B_i$. $i$'s utility for the input good is:
\begin{equation*}
        u_{i, \input} (x) =
    \begin{cases}
        a\cdot x & x \leq t_i\\ a \cdot t_i & x\geq t_i,
    \end{cases}
\end{equation*}
for an instance-wide parameter $a \gg 1$. We require that $t_i \leq 1$. 
For the output good, the utility function is $u_{i, \out}(x) = x$. For all other goods $g$, the utility function is $u_{i, g}(x) = 0$.

We use the notation $\inv(\input,\out,t_i,B_i)$ to denote an inverter with input good $\input$, output good $\out$, anti-endowment $t_i$, and budget $B_i$. We require that $\input{}$ and $\out$ are distinct.
\end{definition}

The intuition behind the inverter is that it acts as a NOT gate. As $a$ is much larger than $1$, the inverter has a strong preference for the first $t_i$ units of the input good.
If the price of the input good is high, the inverter will spend most of her money on the input good, leaving a very small amount of money to spend on the output good. 
In our constructions, this will force the output good to have a low price.
Conversely, if the price of the input good is low, the inverter will have a large amount of budget remaining to spend on the output good.
This will increase the price of the output good.

In our construction every good will be the input to some inverter and the output of some inverter.
Also, all agents in the construction will be inverters.
We record this in the following invariant.
\begin{invariant}
    \label{invariant:all-goods-are-inputs-outputs}
    All agents in our construction are inverters.
    Each good $g$ is an input to at least one inverter $i$ and the output of at least one inverter $i'$.
\end{invariant}

\subsection{Properties of inverters}

To prove \Cref{theorem:ppad-hardness-of-approximate-ce}, we will prove several lemmas for any inverter.
These lemmas are quite general, and some apply even for $(\varepsilon, \dm)$-CEs with $\varepsilon > 1/3$.

\begin{lemma}
    For any $\varepsilon < 1$ and $\dm < 1$, at an $(\varepsilon,\dm)$-CE, all goods $g$ have positive prices.
\end{lemma}

\begin{proof}
    Suppose that for a good $g$, the price $p_g$ is $0$.
    By \Cref{invariant:all-goods-are-inputs-outputs}, every good is an output to at least one inverter $i$. So, $i$ has a non-satiated utility for good $g$. Hence, it is feasible for agent $i$ to receive an unbounded amount of good $g$ and an unbounded amount of utility.
    Hence, the supremum of the agent's feasible utility is infinite.
    As a result, there is no finite bundle that is optimal, or even $(1-\dm)$-optimal.
    This contradicts the equilibrium conditions.
\end{proof}

\begin{lemma}
    \label{lemma:lower-bound-on-output-good-spend}
    Let $(\xx, \pp)$ be an $(\varepsilon, \dm)$-CE with $\varepsilon < 1$ and $\dm < 1$.
    Then, consider an inverter $i = \inv(\input{}, \out, t_i, B_i)$.
    Then, $\pout \cdot x_{i, \out} \geq B_i - t_i \pin - \dm(B_i+a\cdot t_i \cdot \pout)$.
    In particular, as $t_i \leq 1$, this implies $\pout \cdot x_{i, \out} \geq B_i - t_i \pin - \dm(B_i+a \cdot \pout)$.
\end{lemma}

\begin{proof}
    Denote as  $z_\out$ the amount of money spent by $i$ on $\out$, that is $z_\out = x_{i, \out} \cdot \pout$.
    Agent $i$'s utility from $\input{}$ is $u_\input{}=a\cdot \min(t_i, x_{i, \input{}})$ and from $\out$ it is $u_{\out} = {z_\out}/{\pout}$.
    Then, agent $i$'s total utility $U$ at allocation $\xx$ is $u_\input{} + u_\out$. Agent $i$'s maximum utility $U_\mathit{opt}$ can be bounded below as follows:
    \begin{equation*}
        U_\mathit{opt} \geq u_\input{} + (B_i -t_i \pin)/{\pout}.
    \end{equation*}

    As bundles are $(1-\dm)$-optimal, we have that $U \geq (1-\dm)U_\mathit{opt}$.
    So:
    \begin{align*}
        u_\input{} + u_\out &\geq (1-\dm)u_\input{} + (1-\dm)(B_i-t_i p_\input{})/{\pout} \iff\\
        \frac{z_\out}{\pout} &\geq (-\dm)u_\input{} + (1-\dm)(B_i-t_i p_\input{})/{\pout} \iff\\
        z_\out & \geq (-\dm)u_\input{} \pout + (1-\dm)(B_i-t_i p_\input{})  \\
        & \geq (-\dm)a t_i \pout + (1-\dm)(B_i-t_i p_\input{})  \\
        & \geq (B_i-t_i p_\input{}) - \dm(B_i-t_i p_\input{}) -\dm a t_i \pout   \\
        & = (B_i-t_i p_\input{}) - \dm(B_i -t_i p_\input{}+a t_i \pout) \\
        & \geq (B_i-t_i p_\input{}) - \dm(B_i +a\cdot t_i \cdot \pout),\\
        & \geq (B_i-t_i p_\input{}) - \dm(B_i +a\pout),\\
    \end{align*}
    where we used that $u_\input{} \leq at_i$ and $t_i \leq t \leq 1$.
\end{proof}

\begin{lemma}
    \label{lemma:lower-bound-on-input-good-spend-1}
    Let $(\xx, \pp)$ be an $(\varepsilon, \dm)$-CE with $\varepsilon < 1$ and $\dm < 1$.
    Fix an inverter $i = \inv(\input{}, \out, t_i, B_i)$. If we have $\frac{a}{\pin} \geq \frac{2}{\pout}$, then $\pin \cdot x_{i, \input{}} \geq \min(B_i, t_i\pin) -2B_i\dm$ and $\pout \cdot x_{i, \out} \leq \max(0, B_i- t_i\pin) + 2 B_i\dm$.
\end{lemma}

\begin{proof}
    Let $z_\input{}$ denote the money spent by $i$ on good $\input{}$, i.e., $z_\input{} =\pin \cdot x_{i, \input{}}$. The total utility $U$ of agent $i$ can be bounded as follows:

    \begin{equation*}
        U \leq \zin \frac{a}{\pin} + (B_i - \zin) \frac{1}{\pout}.
    \end{equation*}
    On the other hand, using the assumption that $a/\pin \geq 2/\pout$, agent $i$'s optimal utility $\Uopt$ is 
    \begin{equation*}
        \Uopt = \min(B_i, t_i\pin)\frac{a}{\pin} + (B_i - \min(B_i, t_i\pin))\frac{1}{\pout}.
    \end{equation*}
    By $(1-\dm)$-optimality, we have that $U\geq (1-\dm)\Uopt$. Hence:
    \begin{align*}
        \zin \frac{a}{\pin} + (B_i - \zin) \frac{1}{\pout} &\geq (1-\dm) \left(\min(B_i, t_i\pin)\frac{a}{\pin} + (B_i - \min(B_i, t_i\pin))\frac{1}{\pout}\right) \iff \\
        \left(\frac{a}{\pin} - \frac{1}{\pout}\right) \zin &\geq (1-\dm) \left(\min(B_i, t_i\pin)\frac{a}{\pin} + (B_i - \min(B_i, t_i\pin))\frac{1}{\pout}\right)- \frac{B_i}{\pout} \\
        &= (1-\dm) \left(\min(B_i, t_i\pin)\left(\frac{a}{\pin} - \frac{1}{\pout}\right) + \frac{B_i}{\pout}\right)- \frac{B_i}{\pout} \\
        &= (1-\dm) \left(\frac{a}{\pin} - \frac{1}{\pout}\right)\min(B_i, t_i\pin) - \dm\frac{B_i}{\pout}.
    \end{align*}
    Notice that by our assumption $\frac{a}{\pin} - \frac{1}{\pout} \geq \frac{1}{\pout}$ holds, and so $1 \geq \frac{1}{\pout}(\frac{a}{\pin} - \frac{1}{\pout})^{-1} > 0$ holds. Hence:
    
    \begin{align*}
         \zin & \geq (1-\dm) \min(B_i, t_i\pin) - \dm B_i \implies \\
        \zin & \geq \min(B_i, t_i\pin) - 2\dm B_i.
    \end{align*}
    This proves the first inequality. We can deduce the second inequality immediately by noticing that $z_\out \leq B_i - \zin$.
\end{proof}

\begin{lemma}
    Let $(\xx, \pp)$ be an $(\varepsilon, \dm)$-CE with $\varepsilon < 1/3$ and $\dm < 1$.
    Consider an inverter $i$ with $i = \inv(\input, \out, t_i, B_i)$. If $\frac{a}{\pin} \leq \frac{2}{\pout}$, then $x_{i, \input} \cdot p_{\input{}} \geq \min(B_i, \pin t_i) - 6{\pin}/{a} - \dm B_i$.
    \label{lemma:lower-bound-on-input-good-spend-2}
\end{lemma}

\begin{proof}
    Let $\zin$ and $\zout$ be the amount of money spent by agent $i$ on goods $\input$ and $\out$ respectively.
    Using the assumption that $a/\pin \leq 2/\pout$ and the fact that $x_{i, \out} \leq 1 + \varepsilon \leq 2$ holds, we are able to immediately deduce that:
\begin{equation*}
    z_\out = \pout \cdot x_{i, \out} \leq 2\pout \leq \frac{4\pin}{a}.
\end{equation*}

Separately, the utility $U$ of agent $i$ is at most $\zin \frac{a}{\pin} + z_\out{} \frac{1}{\pout}.$
Notice that we can bound the optimal utility $\Uopt$ of agent $i$ as follows:

\begin{equation*}
    \Uopt \geq \min(B_i- z_\out{}, \pin t_i)\frac{a}{\pin} + z_\out{} \frac{1}{\pout}.
\end{equation*}

We know that $U \geq (1-\dm) \Uopt$. Hence:

\begin{align*}
    \zin \frac{a}{\pin} + z_\out{} \frac{1}{\pout} &\geq (1-\dm)\left(\min(B_i- z_\out{}, \pin t_i)\frac{a}{\pin} + z_\out{} \frac{1}{\pout}\right) \iff\\
    \zin \frac{a}{\pin} + z_\out{} \dm\frac{1}{\pout} &\geq (1-\dm)\left(\min(B_i- z_\out{}, \pin t_i)\frac{a}{\pin}\right) \iff\\
    \zin + z_\out{} \dm\frac{1}{\pout} \frac{\pin}{a} &\geq (1-\dm)\left(\min(B_i- z_\out{}, \pin t_i)\right) \\
\end{align*}

We know that $\dm \frac{z_\out}{\pout} = \dm x_{i, \out} \leq 2$ as $x_{i,\out} \leq 1 +\varepsilon \leq 2$ and $\dm \leq 1$. Additionally, we have already proved the fact that $z_\out \leq \frac{4\pin}{a}$.
Combining these facts we deduce the following: 
\begin{align*}
    \zin &\geq  (1-\dm)\min(B_i- z_\out{}, \pin t_i) - 2 \frac{\pin}{a} \\
    &= \min(B_i- z_\out{}, \pin t_i) -\dm \min(B_i- z_\out{}, \pin t_i) - 2 \frac{\pin}{a}\\
    &\geq \min(B_i- z_\out{}, \pin t_i) -\dm B_i - 2 \frac{\pin}{a} \\
    &\geq  \min(B_i, \pin t_i) - z_\out{} - \dm B_i- 2 \frac{\pin}{a} \\    
    &\geq  \min(B_i, \pin t_i) - 6 \frac{\pin}{a}- \dm B_i,
\end{align*}
as required.
\end{proof}

\begin{corollary}
    \label{corollary:lower-bound-on-input-good-spend}
    For any inverter $i$, where $i = \inv(\input{}, \out, t_i, B_i)$, we have that $x_{i, \input{}} \cdot \pin \geq \min(B_i, \pin t_i) - 6 \frac{\pin}{a} - 2\dm B_i$.
\end{corollary}

\begin{proof}
    This is a direct corollary from the fact that the quantity $\min(B_i, \pin t_i) - 6 \frac{\pin}{a} - 2\dm B_i$ is less than both the lower bounds in \Cref{lemma:lower-bound-on-input-good-spend-1,lemma:lower-bound-on-input-good-spend-2}.
\end{proof}

\section{Key invariants}
\label{section:invariants}

When reasoning about inverters we will repeatedly rely on key invariants.
We factor these out for clarity of exposition.
Also, doing so allows us to generalise our results easily in \Cref{section:CEEI} for CEEI.

We start by setting a global constant $H$ that is equal to $3/2$.
This constant will be used to interpret the value of goods in our reduction as explained in the beginning of \Cref{section:technical-section}.

Now, we introduce our second invariant.
Each good $g$ may be the input to multiple inverters $i$.
Each inverter $i$ values the first $t_i$ units of her input good at a large positive slope $a$.
The quantity $t_i$ is agent $i$'s anti-endowment.
In our constructions, we will ensure that exactly $2/3$ units of each good $g$ act as anti-endowments for inverters.
We will refer to this global constant as $t$, i.e., $t = 2/3$.
We express this formally.

\begin{invariant}
    \label{invariant:anti-endowment-is-t}
    Let $g$ be a good in our construction.
    Let $\inv_1, \ldots, \inv_c$ be the $c$ inverters for whom good $g$ is an input good. 
    Let $\inv_i = \inv(g, \out_i, t_i, B_i)$. Then, we will ensure that $\sum_{i = 1}^c t_i = t=  \frac{2}{3}$. In particular, as all $t_i$ are non-negative, for all $i$, $t_i \leq 2/3$.
\end{invariant}

We will separately enforce a global upper bound on the budgets of the inverters.
\begin{invariant}
    \label{invariant:bound-on-bi-over-ti}
    For any inverter $i$, where $i = \inv(\input{}, \out, t_i, B_i)$, we require that $\frac{B_i}{t_i} \leq H$. Given \Cref{invariant:anti-endowment-is-t}, this implies that $B_i \leq 1$.
\end{invariant}

We also set a lower bound on the budget of an inverter. This may depend on $\varepsilon$.
\begin{invariant}
    \label{invariant:lower-bound-on-agent-budgets}
    For each $\varepsilon< 1/3$, there exists a positive lower bound $B_{\min}^\varepsilon$ 
    such that all budgets of agents are at least $B_{\min}^\varepsilon$.
    The value $B_{\min}^\varepsilon$ depends only on $\varepsilon$.
\end{invariant}

For each good $g$, only inverters for whom $g$ is an input or an output good have positive utility for it. We set an upper bound on the total budget of these agents.
\begin{invariant}
    \label{invariant:bounded-budget-for-agents-interested-in-good}
    For each good $g$, let $I_g$ be the set of agents for which $g$ is an input good and $O_g$ the set of agents for which $g$ is an output good.
    Then, the sum of budgets of agents in $I_g$ and $O_g$ is at most $3tH$.
    For all goods $g$,
    \begin{equation*}
        \sum_{i \in I_g \cup O_g} B_i \leq 3tH = 3.
    \end{equation*}
\end{invariant}

We also set a bound on the number of agents a good can be an input or output for that may depend on $\varepsilon$.\footnote{The attentive reader will notice that \Cref{invariant:lower-bound-on-agent-budgets,invariant:bounded-budget-for-agents-interested-in-good} together imply \Cref{invariant:constant-degree}. Presenting \Cref{invariant:constant-degree} as a separate invariant eases presentation in later sections.}

\begin{invariant}
    \label{invariant:constant-degree}
    For a fixed $\varepsilon < 1/3$, each good $g$ is an input to at most $D_\varepsilon$ inverters and an output of at most $D_\varepsilon$ inverters. The number $D_\varepsilon$ depends only on $\varepsilon$. Without loss of generality we will assume that $D_\varepsilon \geq 2$.
\end{invariant}

Finally, we require that the number of agents in our constructions of NAND and PURIFY gates depend only on $\varepsilon$.
\begin{invariant}
    \label{invariant:constant-number-of-buyers-in-a-gate}
    For a fixed $\varepsilon < 1/3$, the maximum number of agents in a NAND or a PURIFY gate is at most $K_\varepsilon$. The number $K_\varepsilon$ depends only on $\varepsilon$.
\end{invariant}

\subsection{Consequences of the invariants}

We have already set $H = \frac{3}{2}$, and now set $L = \frac{100}{a}$ for $a$ that appears in the definition of the inverter.

As inverter agents are only purchasing approximately optimal bundles, they may be allocated fractions of goods for which they have zero utility.
This includes agents purchasing beyond their cap for their input good or purchasing any good that is not their input or output good.
Fix a good $g$ that is the input good of inverters $\inv_1, \ldots, \inv_k$, with $\inv_i = \inv(g, \out_i, t_i, B_i)$.
Let $S_g$ be the set of agents for which good $g$ is neither an input nor an output good.
For an allocation $\xx$, let $u_g$ be the total quantity of good $g$ allocated on segments of zero marginal utility.
Then, by definition:

\begin{equation*}
    u_g = \sum_{j \in S_g}x_{j, g} + \sum_{i = 1}^k \max(x_{i, g} - t_i, 0).
\end{equation*}
Denote the amount of money spent for these ``unused'' segments to be $f_g$. Then, we have that $f_g = p_g \cdot u_g$.
We say that a good $g$ is $X$-faulty if $f_g > X$.
We say that a gate is $X$-faulty if any of the items in the gate are $X$-faulty.

\begin{lemma}
    \label{lemma:max-price}
    Let $(\xx, \pp)$ be an $(\varepsilon,\dm)$-CE, with $\varepsilon < 1/3$.
    Suppose that a good $g$ is not $X$-faulty.
    Then, its maximum price is at most $\frac{3tH+X}{1-\varepsilon} < \frac{9+3X}{2}$.
    In particular, for $X \leq 1$, if $g$ is not $X$-faulty then $p_g \leq 6$.
\end{lemma}

\begin{proof}
    For every good $g$, by \Cref{invariant:bounded-budget-for-agents-interested-in-good}, the total amount of budget of agents for whom good $g$ is an input or an output is at most $3tH$.
    As other agents may spend less than $X$ units of money on $g$, we deduce that the total expenditure on $g$ is at most $3tH +X$.
    As the good has to $\varepsilon$-clear, we can substitute $t = \frac{2}{3}$, $H = \frac{3}{2}$ and use $\varepsilon < \frac{1}{3}$, to conclude that $p_g \leq \frac{3tH+X}{1-\varepsilon} < \frac{9+3X}{2}$.
\end{proof}

For equilibria where agents purchase approximately optimal bundles, we will prove that if a good is not \emph{too faulty}, the inverters will interact as desired.
Suppose that $\dc$-\PureCircuit is \PPAD{}-hard for $\dc > 0$.
We will set $F = \FF$ and require that $F \leq 1$. By \Cref{lemma:max-price}, this implies that all goods that are not $F$-faulty have a maximum price of $6$.
For positive $\dc$, the requirement that $F \leq 1$ can be equivalently rewritten as:

\begingroup
\crefalias{equation}{inequality}
\begin{equation}
    \label{ineq:f-leq-1}
    \boxed{
        \dm \leq \frac{\dc}{28 D_\varepsilon  K_\varepsilon a}.
    }
\end{equation}
\endgroup

On the other hand notice that if we consider equilibria where $\dm = 0$, then every good is not $0$-faulty.
If there is no positive $\dc$ such that $\dc$-\PureCircuit is \PPAD-hard, we set $F = 0$.
We show the following bounds on the spend of an inverter if a good is not $F$-faulty.

\begin{lemma}
    \label{lemma:lower-and-upper-bound-on-input-good-spend}
    Let $(\xx, \pp)$ be an $(\varepsilon, \dm)$-CE with $\varepsilon < 1/3$.
    Consider a good $g$ that is not $F$-faulty.
    Then, consider the set of agents $A$ for which $g$ is not an output good. Let $z$ be the amount of money agents in $A$ spend on $g$. Then, we claim that:
    \begin{itemize}
        \item The amount $z$ is at most $\frac{2}{3}p_g + F$.
        \item Suppose $g$ is the input good to exactly $c$ inverters $\inv_1, \ldots, \inv_c$, with $\inv_i = \inv(g, \out_i, t_i, B_i)$. 
        Denote the sum $\sum_{i = 1}^{c} B_i$ as $B$. Then, $z$ is at least $\frac{2}{3} p_g - \frac{9c}{a} - 2\dm B$ or $p_g \geq \min_{i \in [c]}(\frac{B_i}{t_i})$.
    \end{itemize}
\end{lemma}

\begin{proof}
    For the upper bound, notice that by \Cref{invariant:anti-endowment-is-t}, the fraction of good $g$ that acts as an anti-endowment for inverters is exactly $t = 2/3$. Hence, by the definition of $F$-faultiness, the maximum amount that can be spent on $g$ by agents in $A$ is $\frac{2}{3}p_g$ plus at most $F$ units of money.

    For the lower bound, suppose that $p_g \leq \min_{i \in [c]}(\frac{B_i}{t_i})$.
    Then, we can apply \Cref{corollary:lower-bound-on-input-good-spend} to all agents $\inv_i$. So, denote as $z_{i, \input}$ the amount spent by $\inv_i$ on good $\input$.
    Then, we can use that for all $i \in [c]$, $t_i p_g \leq B_i$ to deduce that:
    \begin{align*}
         z_{i, \input} &\geq \min(B_i, p_g t_i) - \frac{6p_g}{a} - 2 \dm B_i \implies\\
        z_{i, \input} &\geq p_g t_i - \frac{6 B_i}{t_i a} - 2 \dm B_i 
    \end{align*}

    Let $\zin$ the total amount spent by agents $\inv_1, \ldots, \inv_c$ on $\input{}$. From \Cref{invariant:anti-endowment-is-t,invariant:bound-on-bi-over-ti}, we know that $\sum_{i \in [c]}t_i = \frac{2}{3}$ and $\frac{B_i}{t_i} \leq H = \frac{3}{2}$, hence:

    \begin{equation*}
        \zin \geq \frac{2}{3}p_g - \frac{9c}{a} - 2 B\dm. \qedhere
    \end{equation*}
\end{proof}

Using the machinery we have in place, we can present the key lemma that underpins our proofs in \Cref{section:gates}.

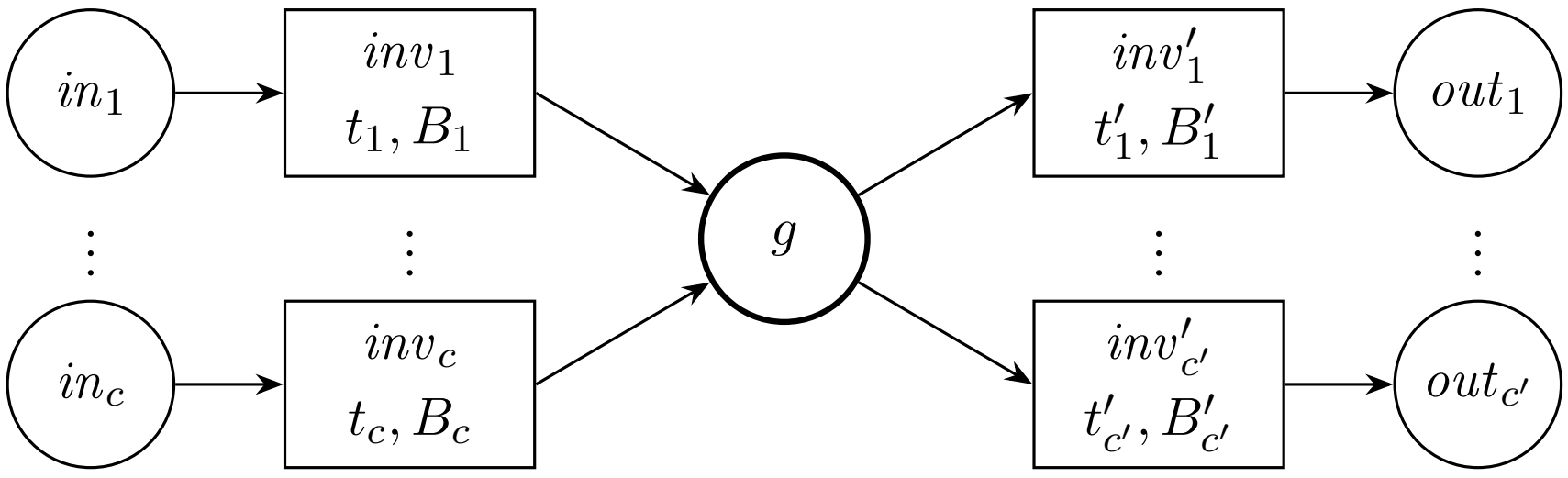
\begin{figure}[!t]
    \centering
    \begin{tikzpicture}[
  >={Stealth[length=2mm]},
  semithick,
  good/.style={draw, circle, minimum size=12mm, inner sep=2pt},
  inverter/.style={draw, minimum width=18mm, minimum height=12mm, align=center, inner sep=3pt}
]
  \node[good] (in1) at (-5,1.05) {$\mathit{in}_1$};
  \node[good] (inc) at (-5,-1.05) {$\mathit{in}_c$};
  \node[inverter] (inv1) at (-2.7,1.05)
    {$\mathit{inv}_1$\\[2pt]$t_1, B_1$};
  \node[inverter] (invc) at (-2.7,-1.05)
    {$\mathit{inv}_c$\\[2pt]$t_c, B_c$};
  \node[good, very thick] (g) at (0,0) {$g$};
  \node[inverter] (invprime1) at (2.7,1.05)
    {$\mathit{inv}'_1$\\[2pt]$t'_1, B'_1$};
  \node[inverter] (invprimec) at (2.7,-1.05)
    {$\mathit{inv}'_{c'}$\\[2pt]$t'_{c'}, B'_{c'}$};
  \node[good] (out1) at (5,1.05) {$\mathit{out}_1$};
  \node[good] (outc) at (5,-1.05) {$\mathit{out}_{c'}$};
  \foreach \column in {-5,-2.7,2.7,5}
    \node at (\column,0) {$\vdots$};

  \draw[->] (in1) -- (inv1);
  \draw[->] (inc) -- (invc);
  \draw[->] (inv1.east) -- (g);
  \draw[->] (invc.east) -- (g);
  \draw[->] (g) -- (invprime1.west);
  \draw[->] (g) -- (invprimec.west);
  \draw[->] (invprime1) -- (out1);
  \draw[->] (invprimec) -- (outc);
\end{tikzpicture}
    \caption{The inverters in \Cref{lemma:generalised-upper-and-lower-bounds}. The central good is the output of the inverters on the left and the input of those on the right.}
    \label{fig:generalised-inverter-price-bounds}
\end{figure}

\begin{lemma}
    \label{lemma:generalised-upper-and-lower-bounds}
    Let $(\xx, \pp)$ be an $(\varepsilon,\dm)$-CE with $\varepsilon < 1/3$.
    Consider a good $g$. List the $c$ inverters for which good $g$ is an output good as $\inv_1, \ldots, \inv_c$. For $i \in [c]$, we have that $\inv_i = \inv(\input{}_i, g, t_i, B_i)$.
    List also the $c'$ inverters for which good $g$ is an input good as $\inv_1', \ldots, \inv_{c'}'$. For $i' \in [c']$ we have that $\inv_{i'}' = \inv(g, \out_{i'}, t_{i'}', B_{i'}')$.
    Let $B = \sum_{i \in [c]} B_i$ and $B' = \sum_{i' \in[c']} B_{i'}'$.
    The setup for this proof can be seen diagrammatically in \Cref{fig:generalised-inverter-price-bounds}.

    Suppose the following conditions hold:
    \begin{itemize}
        \item All the input goods are distinct from all the output goods: for $i \in [c], i' \in [c']$ $\input_i \neq \out_{i'}$.
        \item None of the goods $\input{}_i$ or  $g$ are $F$-faulty.
    \end{itemize}
    Then, there exists a lower bound on $a$ that only depend on $\varepsilon$ and a positive upper bound on $\dm$ that only depend on $a$ and $\varepsilon$ that are jointly satisfiable, such that the following two points hold.
    \begin{itemize}
        \item Suppose that there is $S\subseteq [c]$, such that for all $i \in S$, $p_{\input{}_i} \leq L$. Let $B_S = \sum_{i \in S} B_i$. Then $p_g \geq \min\left(\frac{2}{1+\varepsilon}B_S, \min_{j \in [c']} \left(\frac{B_j'}{t_j'}\right)\right)$.
        \item If for all $i \in [c]$, $p_{\input{}_i} \geq \frac{B_i}{t_i}$ holds, then $p_g \leq L$.
    \end{itemize}
\end{lemma}

\begin{proof}
    If $p_g \geq \min_{i' \in [c']} \left(\frac{B_{i'}'}{t_{i'}'}\right)$, then the first point of the lemma is proven.
    Suppose instead that $p_g < \min_{i' \in [c']} \left(\frac{B_{i'}'}{t_{i'}'}\right)$.
    By \Cref{lemma:lower-bound-on-output-good-spend}, for each $i\in S$, we have that $p_g \cdot x_{\inv_i, g} \geq B_i - t_ip_{\input{}_i} - \dm(B_i + a \cdot p_g)$.
    Let $x_{S, g} = \sum_{i \in S} x_{\inv_i, g}$.
    By summing up over $i$ and using \Cref{invariant:anti-endowment-is-t}, we conclude that:

    \begin{align*}
        p_g \cdot x_{S, g} &\geq B_S -t\abs{S}\max_{i \in S}{p_{\input_i}}-\dm(B_S + a \cdot \abs{S} \cdot p_g) \\
         &\geq B_S -t\abs{S}L-\dm(B_S + a \cdot \abs{S}  \cdot p_g).
    \end{align*}
    By our assumption that $p_g < \min_{i' \in [c']}\left(\frac{B_{i'}'}{t_{i'}'}\right)$, we can use \Cref{lemma:lower-and-upper-bound-on-input-good-spend} to conclude that agents $\inv'_1, \ldots, \inv_{c'}'$ spend at least $\frac{2}{3}p_g - \frac{9c'}{a} - 2B'\dm$ on good $g$.
    By definition, this means that at least $\frac{2}{3} - \frac{9c'}{ap_g} - \frac{2B'\dm}{p_g}$ units of $g$ are allocated to agents $\inv_1', \ldots, \inv_{k'}'$.
    As good $g$ must $\varepsilon$-clear, the agents $\inv_1, \ldots, \inv_k$ may purchase at most $\frac{1}{3} + \varepsilon + \frac{9c'}{ap_g} + \frac{2B'\dm}{p_g}$ units of good $g$. Hence, we can use this quantity as an upper bound to $x_{S,g}$ and deduce that:
    \begin{align*}
         p_g &\geq \frac{B_S -t\abs{S}\frac{100}{a}-\dm(B_S + a \cdot \abs{S}  \cdot p_g)}{\frac{1}{3} + \varepsilon + \frac{9c'}{ap_g} + \frac{2B'\dm}{p_g}} \implies\\
         \left(\frac{1}{3} + \varepsilon\right)p_g + \frac{9c'}{a} + 2B'\dm &\geq B_S -\frac{100}{a}\abs{S}t-\dm(B_S + a \cdot \abs{S}  \cdot p_g) 
         \implies \\
          p_g &\geq \frac{B_S -\frac{100}{a}\abs{S}t-\dm(B_S + a \cdot \abs{S}  \cdot p_g) -  \frac{9c'}{a} - 2B'\dm}{\frac{1}{3} + \varepsilon}\\
          &= \frac{B_S}{\frac{1}{3}+\varepsilon} -\frac{\frac{100}{a}\abs{S}t +\dm(B_S + a \cdot \abs{S}  \cdot p_g) +  \frac{9c'}{a} + 2B'\dm}{\frac{1}{3} + \varepsilon}.
    \end{align*}

    Since we assume that none of the goods are $F$-faulty, we can use \Cref{lemma:max-price} to deduce that the price $p_g$ is bounded above by $6$.
    By \Cref{invariant:constant-degree}, $\abs{S}$ and $c'$ are bounded above by $D_\varepsilon$.{}
    We wish to show that the lower bound is at least $\frac{2}{1+\varepsilon}B_S$.
    We can do so as follows.
    \begin{align*}
        \frac{B_S}{\frac{1}{3}+\varepsilon} -\frac{\frac{100}{a}D_\varepsilon t +\dm(B_S + a \cdot D_\varepsilon  \cdot 6) +  \frac{9D_\varepsilon}{a} + 2B'\dm}{\frac{1}{3} + \varepsilon} \geq \frac{2B_S}{1+\varepsilon} \iff\\
        (1+\varepsilon) {B_S} -(1+\varepsilon)\left(\frac{100}{a}D_\varepsilon t +\dm(B_S + a \cdot D_\varepsilon  \cdot 6) +  \frac{9D_\varepsilon}{a} + 2B'\dm\right)\geq \left({\frac{2}{3} + 2\varepsilon}\right)  {B_S} \iff\\
        \left(\frac{1}{3}-\varepsilon\right) B_S \geq (1+\varepsilon)\left(\frac{100}{a}D_\varepsilon t +\dm(B_S + a \cdot D_\varepsilon  \cdot 6) +  \frac{9D_\varepsilon}{a} + 2B'\dm\right).
    \end{align*}
    By an assumption of the lemma, we have that $\varepsilon < 1/3$, by \Cref{invariant:anti-endowment-is-t} we have that $t = 2/3$, and by \Cref{invariant:bounded-budget-for-agents-interested-in-good,invariant:lower-bound-on-agent-budgets}, $B_S \in [B_{\min}^\varepsilon, 3]$ and $B'\leq 3$ hold.
    Hence, it suffices to show that:

    \begingroup
    \crefalias{equation}{inequality}
    \begin{align*}
        \left(\frac{1}{3}-\varepsilon\right) B_{\min}^\varepsilon \geq \frac{800}{9a}D_\varepsilon + 8\dm a D_\varepsilon +  \frac{12D_\varepsilon}{a} + 12\dm.
    \end{align*}
    \endgroup
    It suffices to select $a$ such that
    \begingroup
    \crefalias{equation}{inequality}
    \begin{align}
        \frac{12D_\varepsilon}{a} +\frac{800D_\varepsilon}{9a} \leq \frac{1}{2}\left(\frac{1}{3}-\varepsilon\right) B_{\min}^\varepsilon \iff 
        \boxed{a \geq \frac{D_\varepsilon (24+1600/9)}{(1/3 -\varepsilon) B_{\min{}}^\varepsilon},}
        \label{ineq:bound-on-a-1}
    \end{align}
    \endgroup
    and $\dm$ such that
    \begingroup
    \crefalias{equation}{inequality}
    \begin{align}
        8\dm a D_\varepsilon + 12\dm \leq \frac{1}{2}\left(\frac{1}{3}-\varepsilon\right) B_{\min}^\varepsilon \iff 
        \boxed{\dm \leq \left(\frac{1}{16aD_\varepsilon + 24}\right)\left(\frac{1}{3}-\varepsilon\right) B_{\min}^\varepsilon.}
        \label{ineq:bound-on-dm-1}
    \end{align}
    \endgroup
    \Cref{ineq:bound-on-a-1,ineq:bound-on-dm-1} are jointly satisfiable as $(1/3 - \varepsilon)B^{\varepsilon}_{\min} > 0$.
    Notice that the lower bound on $a$ only depends on $\varepsilon$ and the upper bound on $\dm$ depends only on $a$ and $\varepsilon$ as required.
    We have proven that if \Cref{ineq:bound-on-a-1,ineq:bound-on-dm-1} hold and $p_g < \min_{i' \in [c']} \left(\frac{B_{i'}'}{t_{i'}'}\right)$ holds, then $p_g \geq \frac{2}{1+\varepsilon}B_S$, i.e., the first bullet point of the lemma.
    
    We now proceed with the second point of the lemma. That is, there exist satisfiable constraints on $a$ and $\dm$, such that if for all $i\in [c]$, $p_{\input{}_i} \geq \frac{B_i}{t_i}$ holds, then $p_g \leq L$.
    Suppose that for all $i\in [c]$, $p_{\input{}_i} \geq \frac{B_i}{t_i}$ holds.
    Then, if for any good $\input{}_i$ we have that $\frac{a}{p_{\input{}_i}} < \frac{2}{p_g}$, we can deduce that $p_g \leq \frac{2p_{\input{}_i}}{a} \leq \frac{12}{a} < L$. That is because $p_{\input{}_i} \leq 6$ by \Cref{lemma:max-price} and the fact that $\input{}_i$ is not $F$-faulty.
    Consider then, the case where for all $i \in [c]$, we have that $\frac{a}{p_{\input{}_i}} \geq \frac{2}{p_g}$.
    Then, by applying \Cref{lemma:lower-bound-on-input-good-spend-1} to each $\inv_i$, we have that $p_g \cdot x_{\inv_i, g} \leq \max(0, B_i - p_{\input{}_i}t_i) + 2 B_i \dm$.
    We use the lemma's hypothesis that $B_i \leq p_{\input{}_i}t_i$ to deduce that $p_g \cdot x_{\inv_i, g} \leq  2 B_i \dm$
    Summing up across $\inv_i$, the total amount spent on $g$ by all agents $\inv_i$ is at most $2B\dm$. By \Cref{lemma:lower-and-upper-bound-on-input-good-spend}, all other agents may spend at most $\frac{2}{3}p_g +F$ on $g$, bringing the total amount spent on $g$ to $\frac{2}{3}p_g +F+2B\dm$.
    As $g$ must $\varepsilon$-clear, we deduce:
    \begin{align*}
        (1-\varepsilon)p_g &\leq \frac{2}{3} p_g+F+2B\dm \iff \\
        p_g &\leq \frac{F + 2B \dm}{1- \varepsilon - \frac{2}{3}} \\
            &= \frac{F+2B\dm}{\frac{1}{3} -\varepsilon}. 
    \end{align*}

    As $B$ is bounded above by $3$ from \Cref{invariant:bounded-budget-for-agents-interested-in-good} and $F = \FF$, it suffices to require that: 
    \begingroup
    \crefalias{equation}{inequality}
    \begin{align}
        \dm \frac{28 D_\varepsilon K_\varepsilon a/{\dc}+6}{\frac{1}{3} -\varepsilon} \leq L = \frac{100}{a} \iff
        \boxed{
        \dm \leq \frac{100(\frac{1}{3} -\varepsilon)}{28 D_\varepsilon K_\varepsilon a^2/{\dc}+6a}.}
        \label{ineq:bound-on-dm-2}
    \end{align}
    \endgroup
    \Cref{ineq:bound-on-dm-2} is satisfiable as $1/3 - \varepsilon >0$.
    This proves the second point of the lemma. {}
\end{proof}

\begin{lemma}
    \label{lemma:existence-a-and-dm}
    For $\varepsilon < 1/3$ and $\dc >0$, \Cref{ineq:f-leq-1,ineq:bound-on-a-1,ineq:bound-on-dm-1,ineq:bound-on-dm-2} are jointly satisfiable by some $a$ and $\dm$ such that $a \geq 1$ and $\dm > 0$.
\end{lemma}

\begin{proof}
    The only constraint on $a$ comes from \Cref{ineq:bound-on-a-1}. This is a well-defined lower bound as $\varepsilon < 1/3$. As it is a lower bound that depends only on $\varepsilon$, it is trivially satisfiable by some $a \geq 1$.
    Given that $\dc >0$, \Cref{ineq:f-leq-1,ineq:bound-on-dm-1,ineq:bound-on-dm-2} are all well-defined upper bounds on $\dm$.
    As $\varepsilon < 1/3$, they are all positive. For a fixed $\varepsilon$ and $a$, there exists $\dm >0$ such that all three inequalities are satisfied.
    As we can fix $a$ for \Cref{ineq:bound-on-a-1} and then fix $\dm$ to satisfy \Cref{ineq:f-leq-1,ineq:bound-on-dm-1,ineq:bound-on-dm-2}, the inequalities are jointly satisfiable.
\end{proof}

\section{Gates and their correctness}
\label{section:gates}

In this section, we describe how we implement the NAND and PURIFY gates and prove their correctness.
We prove the lemmas in this section for $a$ and $\dm$ that satisfy \Cref{ineq:f-leq-1,ineq:bound-on-a-1,ineq:bound-on-dm-1,ineq:bound-on-dm-2}. Such $a$ and $\dm$ exist by \Cref{lemma:existence-a-and-dm}.
This allows us to use the key tool for this section: \Cref{lemma:generalised-upper-and-lower-bounds}.

\begin{definition}[NAND gate]
    \label{definition:nand-gate}
    We define a NAND($in_1$, $in_2$, out) gate via two inverters: $\inv_1$ and $\inv_2$. We set $\inv_1 = inv(\input_1, \out, t, tH)$ and $\inv_2 = \inv(\input_2, \out, t, tH)$.
\end{definition}

\begin{figure}[!t]
    \centering
    \begin{tikzpicture}[
  >={Stealth[length=2mm]},
  semithick,
  good/.style={draw, circle, minimum size=11mm, inner sep=2pt},
  inverter/.style={draw, minimum width=24mm, minimum height=13mm, align=center, inner sep=3pt}
]
  \node[good] (in1) at (0,0.85) {$\mathit{in}_1$};
  \node[good] (in2) at (0,-0.85) {$\mathit{in}_2$};
  \node[inverter] (inv1) at (2.4,0.85)
    {$\mathit{inv}_1$\\[2pt]$t_1=t,\ B_1=tH$};
  \node[inverter] (inv2) at (2.4,-0.85)
    {$\mathit{inv}_2$\\[2pt]$t_2=t,\ B_2=tH$};
  \node[good] (out) at (5,0) {$\mathit{out}$};

  \draw[->] (in1) -- (inv1);
  \draw[->] (in2) -- (inv2);
  \draw[->] (inv1.east) -- (out);
  \draw[->] (inv2.east) -- (out);
\end{tikzpicture}
    \caption{The NAND gate of \Cref{definition:nand-gate}.}
    \label{fig:nand}
\end{figure}
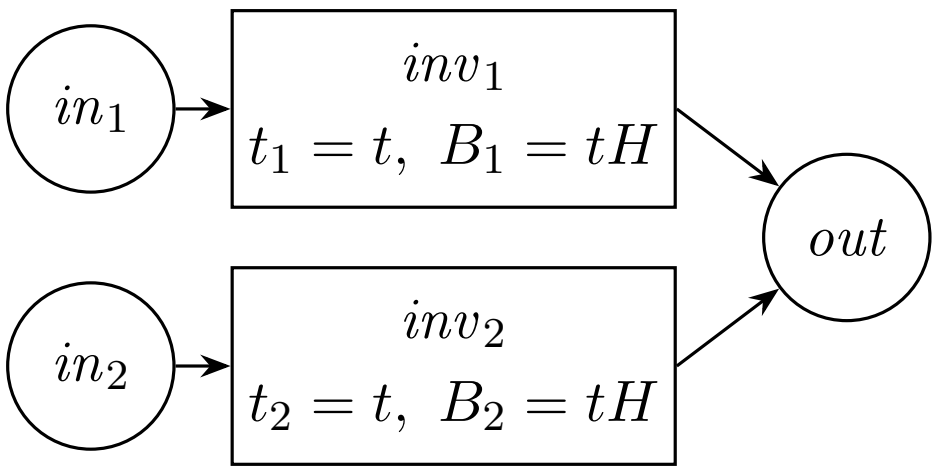

\begin{definition}[AMPLIFY gadget]
    \label{definition:amplify}
    The AMPLIFY$(\input, \out, \gamma)$ gadget has one input and one output good and is parametrised by $\gamma \in (0,1)$.
    Given $\gamma$ and $\varepsilon$, we will select a large \emph{even} integer $k$.
    For this gadget we construct $k-1$ auxiliary goods $g_1, \ldots, g_{k-1}$, and $k$ inverters $inv_i$ with $\inv_i = \inv(g_{i}, g_{i+1}, t= \frac{2}{3}, B_i)$ for $i \in\{0, \ldots, k - 1\}$. 
    Here, we denote as $g_0$ good $\input$ and as $g_k$ good $\out$.

    For $r = \frac{4}{3+3\varepsilon}$, we define the following:
    \begin{itemize}
        \item The budget of the initial agent $B_0$ is $\gamma tH$.
        \item The budget of agent $i$, for $i > 0$, is $\min(r^i B_0, tH)$.
        \item The total number of inverters is the smallest even $k$ such that $k \geq \log_r{(1 / \gamma)}$.
    \end{itemize}  
    Throughout our construction, we will set $\gamma$ such that $L < \gamma H$.
\end{definition}

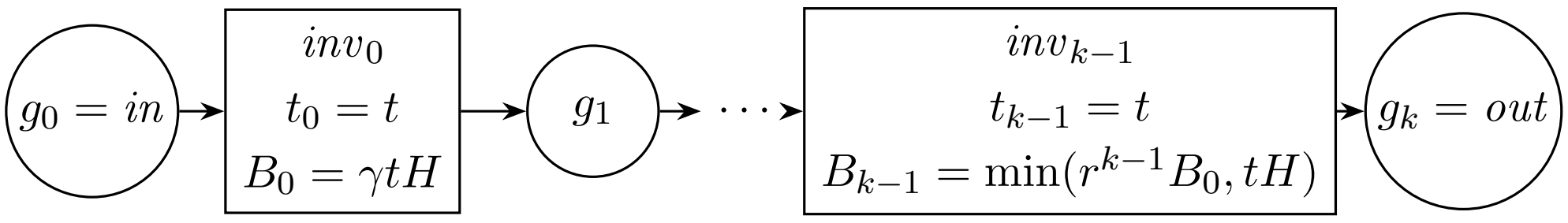
\begin{figure}[!t]
    \centering
    \begin{tikzpicture}[
  >={Stealth[length=2mm]},
  semithick,
  good/.style={draw, circle, minimum size=11mm, inner sep=2pt},
  inverter/.style={draw, minimum height=16mm, align=center, inner sep=4pt}
]
  \node[good] (g0) at (0,0) {$g_0 = \mathit{in}$};
  \node[inverter] (inv0) at (2.1,0)
    {$\mathit{inv}_0$\\[2pt]$t_0=t$\\[2pt]$B_0=\gamma tH$};
  \node[good] (g1) at (4.2,0) {$g_1$};
  \node (middle) at (5.5,0) {$\cdots$};
  \node[inverter] (last) at (8.2,0)
    {$\mathit{inv}_{k-1}$\\[2pt]$t_{k-1}=t$\\[2pt]$B_{k-1}=\min(r^{k-1}B_0,tH)$};
  \node[good] (gk) at (11.5,0) {$g_k=\mathit{out}$};

  \draw[->] (g0) -- (inv0);
  \draw[->] (inv0) -- (g1);
  \draw[->] (g1) -- (middle);
  \draw[->] (middle) -- (last);
  \draw[->] (last) -- (gk);
\end{tikzpicture}
    \caption{The AMPLIFY gadget of \Cref{definition:amplify}.}
    \label{fig:amplify}
\end{figure}

The key technical contribution of this reduction is the AMPLIFY gadget.
It has one input good $\input$, one output good $\out$ and a threshold $\gamma \in (0,1)$.
It will allow us to amplify any signal such that if $\pin \leq L$ then $\pout \leq L$ and if $\pin \geq \gamma H$ then $\pout \geq H$.

Notice that, for $\varepsilon < \frac{1}{3}$, we have that $r > 1$. The choice of $k$ then ensures that $r^k\gamma H\geq H$.

\begin{figure}[!t]
    \centering 
    \begin{tikzpicture}[
  >={Stealth[length=2mm]},
  semithick,
  good/.style={draw, circle, minimum size=11mm, inner sep=2pt},
  gate/.style={draw, rectangle, align=center,
               minimum width=23mm, minimum height=15mm, inner sep=4pt}
]

  \node[good] (in)  at (0,0)   {$\mathit{in}$};
  \node[gate, minimum width=13mm] (not) at (1.9,0) {$\inv_0$\\[2pt]$t_0=\frac23$\\[2pt]$B_0=tH$};;
  \node[good] (aux) at (3.8,0) {$\aux$};

  \node[gate] (inv1) at (6.3,1.6)
    {$\inv_1$\\[2pt]$t_1=\frac13$\\[2pt]$B_1=\frac{1}{4}t_1H$};
  \node[gate] (inv2) at (6.3,-1.6)
    {$\inv_2$\\[2pt]$t_2=\frac13$\\[2pt]$B_2=\frac{1}{2}t_2H$};

  \node[good] (unamp1) at (8.9,1.6)  {$\unamp_1$};
  \node[good] (unamp2) at (8.9,-1.6) {$\unamp_2$};

  \node[gate] (amp1) at (11.5,1.6)
    {AMPLIFY\\[3pt]$\gamma=\frac{1}{8}$};
  \node[gate] (amp2) at (11.5,-1.6)
    {AMPLIFY\\[3pt]$\gamma=\frac{1}{8}$};

  \node[good] (out1) at (13.9,1.6)  {$\out_1$};
  \node[good] (out2) at (13.9,-1.6) {$\out_2$};

  \draw[->] (in) -- (not);
  \draw[->] (not) -- (aux);
  \draw[->] (aux.north east) -- (inv1.west);
  \draw[->] (aux.south east) -- (inv2.west);
  \draw[->] (inv1) -- (unamp1);
  \draw[->] (inv2) -- (unamp2);
  \draw[->] (unamp1) -- (amp1);
  \draw[->] (unamp2) -- (amp2);
  \draw[->] (amp1) -- (out1);
  \draw[->] (amp2) -- (out2);
\end{tikzpicture} 
    \caption{The PURIFY gate.}
    \label{fig:purify}
\end{figure}
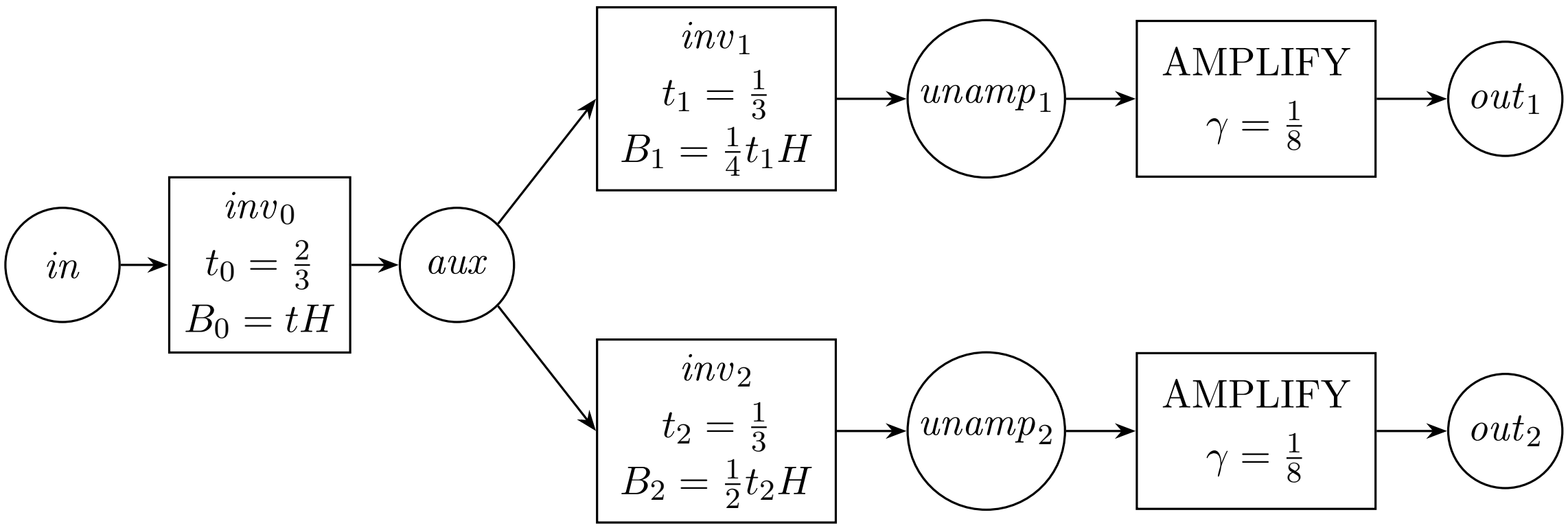

\begin{definition}[PURIFY gate]
    \label{definition:purify-gate}
    The PURIFY$(\input, \out_1, \out_2)$ gate is parametrised by input good $\input$ and output goods $\out_1, \out_2$.
    We construct auxiliary goods $\aux$, $\mathit{unamp}_1$ and $\mathit{unamp}_2$.
    We introduce three inverters $\inv_0, \inv_1$ and $\inv_2$. We define them as follows: $\inv_0 = \inv(\input, \aux, t_0 = \frac{2}{3}, B_0 = tH)$, $\inv_1 = \inv(\aux, \unamp_1, t_1 = \frac{1}{3}, B_1 = \frac{1}{4}t_1H)$ and $\inv_2 = \inv(\aux, \unamp_2, t_2 = \frac{1}{3}, B_2 = \frac{1}{2}t_2 H$). 
    We connect the unamplified goods $\unamp_1$ and $\unamp_2$ to outputs $\out_1$ and $\out_2$ respectively. We do so with two AMPLIFY gadgets: AMPLIFY$(\unamp_1, \out_1, \gamma =\frac{1}{8})$ and AMPLIFY$(\unamp_2, \out_2, \gamma =\frac{1}{8})$. The gate is drawn in \Cref{fig:purify}.
\end{definition}

When we refer to gates, we will refer to the NAND and PURIFY gates. We will separately refer to AMPLIFY as a \emph{gadget}.

\paragraph{The reduction.}
    Given an instance of \PureCircuit and $\varepsilon < 1/3$, we reduce to $(\varepsilon,\dm)$-CE as follows.
    For each variable $x$ in the \PureCircuit{} instance we construct a good $g_x$.
    For each gate constraint in the \PureCircuit{} instance, we add a gate gadget as described in \Cref{definition:nand-gate,definition:purify-gate}.
    Given an $(\varepsilon, \dm)$-CE in the Fisher market instance, we assign the value of $x$ based on the price of good $g_x$.
    If $p_{g_x} \leq L$, then $x = 0$, if $L < p_{g_x} < H$ then $x = \bot$ and if $H \leq p_{g_x}$ then $x = 1$.
    Notice, that for a fixed $\varepsilon$ all gates have constant size.
    Hence, the reduction takes polynomial time.
    
\begin{lemma}
    The Fisher market instances constructed as part of our reduction satisfy \Cref{invariant:all-goods-are-inputs-outputs,invariant:anti-endowment-is-t,invariant:bound-on-bi-over-ti,invariant:bounded-budget-for-agents-interested-in-good,invariant:constant-degree,invariant:constant-number-of-buyers-in-a-gate,invariant:lower-bound-on-agent-budgets}.
\end{lemma}

\begin{proof}
    Most of these statements can be proven by inspecting each gadget and using the fact that in a \PureCircuit instance that every variable is an input and an output to exactly one gate constraint.
    We explicitly point out that the minimum budget of an agent $B_{\min}^\varepsilon$ is $\frac{1}{8}$.
    A good is the input to at most 2 agents and an output of at most 2 agents so $D_\varepsilon = 2$.
    The maximum number of agents in a NAND or PURIFY gate, $K_\varepsilon$ is $2k+3$ with $k$ as defined in \Cref{definition:amplify}.
\end{proof}

As \Cref{invariant:all-goods-are-inputs-outputs,invariant:anti-endowment-is-t,invariant:bound-on-bi-over-ti,invariant:bounded-budget-for-agents-interested-in-good,invariant:constant-degree,invariant:constant-number-of-buyers-in-a-gate,invariant:lower-bound-on-agent-budgets} are satisfied by the Fisher instance, and $a$ and $\dm$ are suitably chosen, we can apply \Cref{lemma:generalised-upper-and-lower-bounds}.
We now prove that the gate constraints in the \PureCircuit are implemented by the gates in the Fisher instance.

\begin{lemma}[Correctness of NAND]
    \label{lemma:nand-correctness}
    Suppose that $(\xx, \pp)$ is a $(\varepsilon, \dm)$-CE for $\varepsilon < 1/3$ and $a$ and $\dm$ satisfy \Cref{ineq:bound-on-a-1,ineq:bound-on-dm-1,ineq:bound-on-dm-2,ineq:f-leq-1}.
    Consider a gate NAND($\input{}_1$, $\input{}_2, \out)$ that is not $F$-faulty.
    Then:
    \begin{itemize}
        \item If $p_{\input{}1} \leq L$ or $p_{\input{}2} \leq L$ then $\pout \geq H$.
        \item If $p_{\input{}1} \geq H$ and $p_{\input{}2} \geq H$ then $\pout \leq L$.
    \end{itemize}
\end{lemma}

\begin{proof}
    This is an application of \Cref{lemma:generalised-upper-and-lower-bounds} with $g = \out{}$.
    The conditions of the lemma are fulfilled: goods $\input{}_1, \input{}_2$ and $\out$ are distinct.
    Also, as the NAND gate is not $F$-faulty, goods $\input{}_1, \input{}_2$ and $\out$ are not $F$-faulty.
    
    The good $\out$ is the input to exactly one NAND or PURIFY gate, in which the inverter taking $\out$ as input has cap $t$ and budget $tH$.
    So, if $p_{\input{}_1} \leq L$, we apply the first bullet of \Cref{lemma:generalised-upper-and-lower-bounds} with $S = \{1\}$ and conclude that $p_g \geq \min(\frac{2}{1+\varepsilon}tH, \frac{tH}{t}) = H$.
    The case where $p_{\input{}_2} \leq L$ can be argued identically.

    If $p_{\input{}_1} \geq H = \frac{B_1}{t_1}$ and $p_{\input{}_2} \geq H = \frac{B_2}{t_2}$, then $p_g \leq L$ follows directly from the second bullet of \Cref{lemma:generalised-upper-and-lower-bounds}.
\end{proof}

\begin{lemma}
    \label{lemma:amplify-intermediate-goods}
    For $\varepsilon < 1/3$, let $(\xx, \pp)$ be a $(\varepsilon, \dm)$-CE with $a$ and $\dm$ satisfy \Cref{ineq:bound-on-a-1,ineq:bound-on-dm-1,ineq:bound-on-dm-2,ineq:f-leq-1}.
    Consider an AMPLIFY$(\input, \out, \gamma)$ gate that is not $F$-faulty. Let $\input{}=g_0, g_1, \ldots, g_{m} = \out$ be the intermediate goods. Then, for all $i \in \{0, 1,\ldots, m-1\}$, if $p_i \leq L$ then $p_{i+1} \geq \min(r^{i+1} \gamma H, H)$ and if $p_i \geq \min(r^i \gamma H, H)$ then $p_{i+1} \leq L$.
\end{lemma}

\begin{proof}
    This is a straightforward application of \Cref{lemma:generalised-upper-and-lower-bounds}.

    Let $g = g_{i+1}$.
    Let us first consider the case where $i \leq m-2$.
    Then, if $p_{i} \leq L$, we have that $p_{i+1} \geq \min(\frac{2}{1+\varepsilon}B_i, \frac{B_{i+1}}{t}) = \min(\frac{2}{1+\varepsilon}r^i\gamma t H, r^{i+1}\gamma H, H)$ , where we used that $B_{i}, B_{i+1} \leq tH$. But, $\frac{2}{1+\varepsilon}t = \frac{4}{3+3\varepsilon} = r$. Hence, $p_{i+1} \geq \min(r^{i+1}\gamma H, H)$ as required.
    
    For $i=m-1$, we only need to observe that the output good $g_m$ is the input to a different gate.
    If good $g$ is the input to a NAND gate or a PURIFY gate, then there is an inverter $i$ and a good $g'$ that is distinct from other goods $g_0, \ldots, g_m$ such that $i = \inv(g, g', t, tH)$.
    In particular, we can apply \Cref{lemma:generalised-upper-and-lower-bounds} with the budget of inverters for which good $g$ is an input good being $tH$.
    Hence, $p_{i+1} \geq \min(\frac{2}{1+\varepsilon}r^{m-1}\gamma tH,\frac{tH}{t}) = \min(r^m\gamma H, H)$, where we used that $\frac{2}{1+\varepsilon}t = r$ as above.
    
    If $p_i \geq \min(r^i\gamma H, H)$, then immediately from \Cref{lemma:generalised-upper-and-lower-bounds}, $p_{i+1} \leq L$.
\end{proof}

\begin{lemma}[Correctness of AMPLIFY]
    For $\varepsilon < 1/3$, let $(\xx, \pp)$ be an $(\varepsilon, \dm)$-CE of a constructed Fisher market. 
    Now, consider an AMPLIFY$(\input{}, \out, \gamma)$ gadget that is not $F$-faulty. Suppose that $L < \gamma H$. Then:
    \begin{itemize}
        \item If $\pin \leq L$, then $\pout \leq L$.
        \item If $\pin \geq \gamma H$, then $\pout \geq H$. 
    \end{itemize}
\end{lemma}
\begin{proof}
    By inductively applying \Cref{lemma:amplify-intermediate-goods}, we get that if $p_0 \leq L$ then for odd $i$, $p_i \geq \min(r^i\gamma H, H)$ and for even $i$, $p_i \leq L$.
    As $k$ is even, $p_k=\pout \leq L$ as required.
    
    Similarly, if $p_0 \geq \gamma H$, then for odd $i$, $p_i \leq L$ and for even $i$, $p_i \geq \min(r^i\gamma H, H)$.
    By \Cref{definition:amplify}, $k \geq \log_r(1/\gamma)$.
    Hence, $p_k = \pout\geq H$ as required.
\end{proof}

Now, consider a PURIFY$(\input{}, \out_1, \out_2)$ gate that is not $F$-faulty.
Then the following sequence of lemmas hold for the gate.

\begin{lemma}
    \label{lemma:purify-inv-0}
    Fix $\varepsilon < 1/3$. Then, there exists a lower bound on $a$ and a positive upper bound on $\dm$ such that, for any $(\varepsilon,\dm)$-CE of a constructed Fisher market and any PURIFY gate that is not $F$-faulty, the following hold:
    \begin{itemize}
        \item If $\pin \leq L$ then $\paux \geq \frac{H}{2}$.
        \item If $\pin \geq H$ then $\paux \leq L$.
    \end{itemize}
    The bounds on $a$ and $\dm$ are jointly satisfiable with \Cref{ineq:bound-on-a-1,ineq:bound-on-dm-1,ineq:bound-on-dm-2,ineq:f-leq-1}.
\end{lemma}

\begin{proof}
    Let us write $z_\aux$ for the amount of money spent by $\inv_0$ on good $\aux$.
    If $\pin \leq L$, by a direct application of \Cref{lemma:lower-bound-on-output-good-spend},  $z_\aux \geq tH - tL - \dm(tH + a\cdot \paux)$ on $\aux$.
    Suppose for a contradiction that $\paux < \frac{H}{2}$.
    Then, we can deduce that $z_\aux \geq tH - tL -\dm(tH + a \cdot \frac{H}{2})$.
    As $\aux$ needs to $\varepsilon$-clear, we know that the price $\paux$ is at least 
    \begin{equation*}
        \frac{tH-tL-\dm(tH+a\cdot\frac{H}{2})}{1+\varepsilon}\geq \frac{2}{3}\frac{H}{1+\varepsilon} - \frac{2}{3}\frac{\frac{100}{a}+\dm(H + aH)}{1+\varepsilon}.
    \end{equation*}
    As $\varepsilon < \frac{1}{3}$, $\frac{2}{3(1+\varepsilon)} H > \frac{H}{2}$.
    We wish to select select $a$ and $\dm$ that guarantee $\paux \geq \frac{H}{2}$.
    It suffices for the following sequence of inequalities hold:
    
    \begin{align*}
        \frac{2}{3}\frac{H}{1+\varepsilon} - \frac{2}{3}\frac{\frac{100}{a}+\dm(H + aH)}{1+\varepsilon} \geq \frac{H}{2} \iff\\
        H - \frac{100}{a}-\dm H(1 + a) \geq \frac{(3+3\varepsilon)H}{4} \iff\\
        \left(1 - \frac{3+3\varepsilon}{4}\right)H \geq 100 a^{-1} + \dm H(1+a).
    \end{align*}
    Hence, it suffices for the following inequalities to hold:

    \begingroup
    \crefalias{equation}{inequality}

    \begin{equation}
        \label{ineq:lower-bound-a2}
        \boxed{
        a \geq 2\left(1 - \frac{3+3\varepsilon}{4}\right)^{-1}\frac{100}{H},}
    \end{equation}

    \begin{equation}
        \label{ineq:lower-bound-dm3}
        \boxed{
        \frac{1}{2}\left(1 - \frac{3+3\varepsilon}{4}\right)(1+a)^{-1}\geq \dm.
        }
    \end{equation}
    \endgroup

    As $\varepsilon < 1/3$, $\left(1 - \frac{3+3\varepsilon}{4}\right)$ is positive.
    Hence, \Cref{ineq:lower-bound-a2} introduces a well-defined lower bound and \Cref{ineq:lower-bound-dm3} can be satisfied by some positive $\dm$ for every choice of $a$.
    \Cref{ineq:lower-bound-a2,ineq:lower-bound-dm3} are jointly satisfiable with \Cref{ineq:bound-on-a-1,ineq:bound-on-dm-1,ineq:bound-on-dm-2,ineq:f-leq-1} as the lower bound on $a$ depends only on $\varepsilon$ and the upper bound on $\dm$ depends only on $\varepsilon$ and $a$.
    
    For the case that $\pin \geq H$, notice that all conditions of \Cref{lemma:generalised-upper-and-lower-bounds} hold.
    Hence, we can apply the lemma and immediately deduce that if $\pin \geq H = \frac{B_0}{t_0}$ then $\paux \leq L$.
\end{proof}

\begin{lemma}
    \label{lemma:purify-unamp-bounds}
    Fix $\varepsilon < 1/3$. Then, there exists a lower bound on $a$ and a positive upper bound on $\dm$ such that, for any $(\varepsilon,\dm)$-CE of a constructed Fisher market and any PURIFY gate that is not $F$-faulty, the following hold:
    \begin{itemize}
        \item If $\paux \leq L$ then $p_{\unamp_1} \geq \frac{H}{8}$.
        \item If $\paux \leq \frac{H}{4}$ then $p_{\unamp_2} \geq \frac{H}{8}$.
        \item If $\paux \geq \frac{H}{4}$ then $p_{\unamp_1} \leq L$.
        \item If $\paux \geq \frac{H}{2}$ then $p_{\unamp_2} \leq L$.
    \end{itemize}
    The bounds on $a$ and $\dm$ are jointly satisfiable with \Cref{ineq:bound-on-a-1,ineq:bound-on-dm-1,ineq:bound-on-dm-2,ineq:f-leq-1,ineq:lower-bound-a2,ineq:lower-bound-dm3}.
\end{lemma}

\begin{proof}
    Notice that we can apply \Cref{lemma:generalised-upper-and-lower-bounds} to $\unamp_1$.
    Suppose $\paux \leq L$. Then as $B_1 = \frac{1}{12}H$ and $\unamp_1$ is the input to an AMPLIFY gate with $\gamma = \frac{1}{8}$, it is the input to exactly one inverter with $t = \frac{2}{3}$ and $B = \frac{1}{8}tH$.
    Hence, applying \Cref{lemma:generalised-upper-and-lower-bounds}, we deduce $p_{\unamp_1} \geq \min(\frac{2}{1+\varepsilon} \frac{1}{12}H, \frac{1}{8}H) \geq \frac{1}{8}H$ as $\varepsilon < \frac{1}{3}$.

    Now, suppose that $\paux \leq \frac{H}{4}$. Suppose for a contradiction that $p_{\unamp_2} < \frac{H}{8}$.
    Then, by \Cref{lemma:lower-bound-on-output-good-spend}, agent $\inv_{2}$ will spend on $\unamp_2$ at least:
    \begin{align*}
        \frac{1}{2}t_2H - t_2\paux - \dm\left(\frac{1}{2}t_2H +a p_{\unamp_2}\right) 
        &> \frac{1}{6} H - \frac{1}{3}\frac{H}{4} - \dm H\left(\frac{1}{6} + a  \frac{1}{8} \right) \\
        & = \frac{1}{12}H - \dm H\left(\frac{1}{6} + a  \frac{1}{8} \right).
    \end{align*}
    Additionally, by \Cref{lemma:lower-and-upper-bound-on-input-good-spend}, the first agent of the AMPLIFY gate will spend at least $\frac{2}{3}p_{\unamp_2} - \frac{9}{a} - 2 \dm \gamma tH$ units of budget on $\unamp_2$. As $\unamp_2$ needs to $\varepsilon$-clear, we have that:

    \begin{align*}
        p_{\unamp_2} &> \frac{\frac{H}{12} - \dm H\left(\frac{1}{6} + \frac{a}{8} \right) + \frac{2}{3}p_{\unamp_2} - \frac{9}{a} - 2 \dm \gamma tH}{1+\varepsilon}\iff \\
         \left(1+\varepsilon\right) p_{\unamp_2} &> \frac{H}{12} - \dm H\left(\frac{1}{6} + \frac{a}{8} \right) + \frac{2}{3}p_{\unamp_2} - \frac{9}{a} - 2 \dm \gamma tH \iff \\         
         p_{\unamp_2} &> \frac{\frac{H}{12} - \dm H\left(\frac{1}{6} + \frac{a}{8} \right)  - \frac{9}{a} - 2 \dm \gamma tH}{\frac{1}{3}+ \varepsilon}.
    \end{align*}
    We wish to show that $p_{\unamp_2} \geq H/8$. Hence, it suffices to require the following sequence of inequalities:
        \begin{align*}
        \frac{\frac{H}{12} - \dm H\left(\frac{1}{6} + \frac{a}{8} \right)  - \frac{9}{a} - 2 \dm \gamma tH}{\frac{1}{3}+ \varepsilon} \geq \frac{H}{8} \iff\\
        {\frac{1}{12} - \dm \left(\frac{1}{6} + \frac{a}{8} \right) - \frac{6}{a} - 2 \dm \gamma t} \geq \frac{1}{8} \left(\frac{1}{3} +\varepsilon\right) \iff\\
        (1/3-\varepsilon)/8 \geq \dm(1/3 + a/8) + 6/a.\\
    \end{align*}

    For the above to hold, it suffices that:

    \begingroup
    \crefalias{equation}{inequality}
    \begin{equation}
        \label{ineq:bound-on-a3}
        (1/3 - \varepsilon)/16 \geq 6/a \iff \boxed{a\geq \frac{96}{1/3-\varepsilon},}
    \end{equation}
    \begin{equation}
        \label{ineq:bound-on-dm-4}
        (1/3 - \varepsilon)/16 \geq \dm(1/3 + a/8) \iff \boxed{\frac{1/3-\varepsilon}{16(1/3 +a/8)} \geq \dm.}
    \end{equation}
    \endgroup

    As $\varepsilon < 1/3$, \Cref{ineq:bound-on-a3} is a well-defined lower bound and \Cref{ineq:bound-on-dm-4} can be satisfied by some positive $\dm$.
    As \Cref{ineq:bound-on-a3} depends only on $\varepsilon$ and \Cref{ineq:bound-on-dm-4} depends only on $a$ and $\varepsilon$, they can be jointly satisfied along with \Cref{ineq:bound-on-a-1,ineq:bound-on-dm-1,ineq:f-leq-1,ineq:bound-on-dm-2,ineq:lower-bound-a2,ineq:lower-bound-dm3}.

    Notice that the conditions of \Cref{lemma:generalised-upper-and-lower-bounds} apply on $p_{\unamp_1}$ and $p_{\unamp_2}$.
    By a direct application of the lemma, we conclude that if $\paux \geq \frac{H}{4}$ then $p_{\unamp_1} \leq L$ and if $\paux \geq \frac{H}{2}$ then $p_{\unamp_2} \leq L$.
\end{proof}

    \begin{lemma}
        Fix $\varepsilon < 1/3$ and select $a$ and $\dm$ that satisfy \Cref{ineq:bound-on-a-1,ineq:bound-on-a3,ineq:bound-on-dm-1,ineq:bound-on-dm-2,ineq:bound-on-dm-4,ineq:f-leq-1,ineq:lower-bound-a2,ineq:lower-bound-dm3}.
        Then, let $(\xx, \pp)$ be an $(\varepsilon, \dm)$-CE of a constructed Fisher market. 
        For a PURIFY gate$(\input{}, \out_1, \out_2)$ that is not $F$-faulty, we have that:
        \begin{itemize}
            \item If $\pin \leq L$ then $p_{\out_1}, p_{\out_2} \leq L$.
            \item If $\pin \geq H$ then $p_{\out_1}, p_{\out_2} \geq H$.
            \item For all values of $\pin$, either $p_{\out_1} \leq L$ or $p_{\out_2} \geq H$.
        \end{itemize}
    \end{lemma}
    \begin{proof}
        If $\pin \leq L$ then $\paux \geq \frac{H}{2}$ by \Cref{lemma:purify-inv-0}.
        Hence, by \Cref{lemma:purify-unamp-bounds}, $p_{\unamp_1}, p_{\unamp_2} \leq L$. Both AMPLIFY gates guarantee that $p_{\out_1}, p_{\out_2} \leq L$.
        If $\pin \geq H$ then $\paux \leq L$ by \Cref{lemma:purify-inv-0}. By \Cref{lemma:purify-unamp-bounds}, $p_{\unamp_1}, p_{\unamp_2} \geq \frac{H}{8}$ and so both AMPLIFY gates guarantee $p_{\out_1}, p_{\out_2} \geq H$.
        Now, if $\paux \leq \frac{H}{4}$ then $p_{\unamp_2} \geq \frac{H}{8}$ and so by amplification, $p_{\out_2} \geq H$.
        Otherwise, if $\paux \geq \frac{H}{4}$ then $p_{\unamp_1} \leq L$ and so by amplification $p_{\out_1} \leq L$.
    \end{proof}

We have proven that if gates are not $F$-faulty, then they are correctly simulated.
In particular, if $\dm = 0$, all gates are correctly simulated. This proves the first part of \Cref{theorem:ppad-hardness-of-approximate-ce}.

Now, suppose that there is a $\dc >0$ such that $\dc$-\PureCircuit{} is \PPAD{}-hard.
Then, to conclude the proof of the \Cref{theorem:ppad-hardness-of-approximate-ce}, we need to show that at most $\dc$ gates in the constructed market may be $F$-faulty.
We do so in the following lemma.
\begin{lemma}
    \label{lemma:simulation-of-most-gates}
    Let $(\xx, \pp)$ be an $(\varepsilon, \dm)$-CE with $\varepsilon < 1/3$.
    For $\dc > 0$ and $\dm>0$, let $F = \FF$. Then, the fraction of $F$-faulty gates is at most $\dc$.
\end{lemma}

\begin{proof}
    Consider an inverter $i$ with $i = \inv(\input, \out, t_i, B_i)$.
    Let $w_i$ be the amount of money spent on segments for which agent $i$ has utility 0.
    That is:
    \begin{equation*}
        w_i = \max(x_{i, \input{}} - t_i, 0)\cdot p_\input{} + \sum_{g \in G\setminus \{\input{}, \out\}}x_{i, g} \cdot p_{g}.
    \end{equation*}
    Suppose agent $\inv_i$ receives utility $U$ and let her optimum utility for price $\pp$ be $\Uopt$.
    Then, we have that $\Uopt \geq U + \frac{w_i}{\pout}$.
    By $(1 -\dm)$-optimality, we deduce that $U \geq (1-\dm) \Uopt$.
    Hence, $\dm \Uopt \geq \frac{w_i}{\pout}$.
    On the other hand, we have that $\Uopt \leq at_i + \frac{B_i}{\pout} \leq a +\frac{1}{\pout}$ where we used \Cref{invariant:anti-endowment-is-t,invariant:bound-on-bi-over-ti} to conclude that $t_i \leq 1, B_i \leq 1$.
    So, we can conclude that $w_i \leq \dm (a \pout + 1)$.

    Now, suppose that $\pout \leq 6 D_\varepsilon$.
    Then as $a > 1$ and $D_\varepsilon \geq 2$,  we have that $w_i \leq 7\dm D_\varepsilon  a$.
    Let $N_+$ the set of buyers whose output good's price is $\pout$ and satisfies $\pout > 6D_\varepsilon$,  and $N_-$ the set of buyers for whom $\pout \leq 6D_\varepsilon$.
    Then, $\sum_i w_i \leq \abs{N_+} + \abs{N_-} 7 D_\varepsilon \dm a$. That is because the budget of agents in $N_+$ is at most 1.

    Now, consider all goods $g$ such that $p_g > 6D_\varepsilon$.
    Then, by \Cref{lemma:max-price}, $g$ must be $4D_\varepsilon - 3$-faulty, and as $D_\varepsilon \geq 2$, it is in particular $2D_\varepsilon$-faulty.
    From \Cref{invariant:constant-degree}, at most $D_\varepsilon$ buyers share the same output good, at least $\abs{N_+}/D_\varepsilon$ goods must be $2D_\varepsilon$-faulty.
    We have that $\sum_{j}f_j \geq 2D_\varepsilon \abs{N_+}/D_\varepsilon = 2 \abs{N_+}$.
    But, we have that  $\sum_{i}w_i = \sum_jf_{j}$ and so $2\abs{N_+} \leq \abs{N_+} + \abs{N_-} \cdot 7 D_\varepsilon \dm a$. This implies that $\abs{N_+} \leq \abs{N_-} \cdot 7 D_\varepsilon \dm a$.
    Hence:
    \begin{equation*}
        \sum_{j}f_j = \sum_i w_i \leq \abs{N_+} + \abs{N_-} \cdot 7 D_\varepsilon \dm a \leq \abs{N_-} \cdot 14 D_\varepsilon \dm a \leq 14 D_\varepsilon \dm n a,
    \end{equation*}
    where $n$ is the number of buyers in the instance.

    Let $m$ be the number of NAND and PURIFY gates.
    As a reminder, $K_\varepsilon$ is the maximum number of agents in a NAND or a PURIFY gate. The number $K_\varepsilon$ depends only on $\varepsilon$ as per \Cref{invariant:constant-number-of-buyers-in-a-gate}.
    So, as every variable appears in at most $2$ gates in a \PureCircuit{} instance, each good will only appear in at most $2$ gates in the corresponding Fisher market. 
    The number of gates that are $F$-faulty is at most:

    \begin{equation*}
        2 \frac{\sum_j f_j}{F} \leq \frac{28 D_\varepsilon \dm n a}{F} = \frac{28 D_\varepsilon \dm n a}{28 D_\varepsilon \dm K_\varepsilon a}  \dc\leq m \dc,
    \end{equation*}
    where we used that ${n}/{K_\varepsilon}\leq m$.
\end{proof}

With the proof of \Cref{lemma:simulation-of-most-gates}, the proof of \Cref{theorem:ppad-hardness-of-approximate-ce} is complete.
\section{Competitive equilibrium with equal incomes}
\label{section:CEEI}

We have proven \Cref{theorem:ppad-hardness-of-approximate-ce}. However, to do so, we constructed agents with different budgets.
We can extend our results to a setting where markets have an additional constraint: for all buyers $i \in A$, their budget $B_i$ is equal. This is referred to in the literature as competitive equilibrium with equal incomes (CEEI).
We now extend \Cref{theorem:ppad-hardness-of-approximate-ce} to markets where every buyer has equal budget. 
\begin{restatable}{theorem}{theoremCeei}
    \label{theorem:ppad-hardness-of-approximate-ceei}
    For all $\varepsilon < \frac{1}{3}$, computing an $(\varepsilon,0)$-CE in a Fisher market is \PPAD-hard.
    Further, suppose that there is a $\dc > 0$ such that it is \PPAD{}-hard to solve $\dc$-\PureCircuit.
    Then, for all $\varepsilon < \frac{1}{3}$, there is a constant $\dm>0$ such that computing a $(\varepsilon, \dm)$-CE in a Fisher market is \PPAD-hard.
    Both statements hold even if all agents have equal budgets and separable linear capped utilities.
\end{restatable}

We first make the observation that the reduction described in \Cref{section:gates} introduces agents with only a constant number of distinct budgets that do not depend on the input.

\begin{lemma}
    Consider the reduction in \Cref{section:gates}. For a fixed rational $\varepsilon < 1/3$, the number of distinct budgets is constant and all budgets are rational.
\end{lemma}
\begin{proof}
    We construct agents for the NAND gate and the PURIFY gate.
    The NAND gate only has agents with budget $tH$.
    For the PURIFY gate, agents $\inv_0, \inv_1$ and $\inv_2$ have budgets $\frac{2}{3}H, \frac{1}{12}H$ and $\frac{1}{6}H$ respectively.
    The PURIFY gate includes two AMPLIFY gadgets with $\gamma = 1/8$.
    For $r = \frac{4}{3+3\varepsilon}$ the agents in the AMPLIFY gadgets have budgets $B_i$ with $B_i = \min(r^i\gamma t H, tH)$ with $0 \leq i \leq k$ with $k \leq \ceil{\log_r(1/\gamma)} + 1$.
    For a fixed $\varepsilon$, this is a constant number of distinct budgets.
    Since $\varepsilon$ is rational, $r$ is also rational and so are all the budgets.
\end{proof}

\paragraph{The reduction.}
Given an instance of \PureCircuit and a fixed rational\footnote{If $\varepsilon$ is irrational, we can find a rational $\varepsilon'$ with $\varepsilon<\varepsilon' < 1/3$ by the density of rational numbers. Hardness for $\varepsilon'$ implies hardness for $\varepsilon$. So, without loss of generality, we can assume that $\varepsilon$ is rational.} $\varepsilon < 1/3$, we construct a Fisher market as described in \Cref{section:gates}.
We then proceed to split each inverter into multiple small copies.
Denote each possible budget as $\frac{p_l}{q_l}$ for natural numbers $p_l, q_l$.
Then as the number of budgets is constant, we can compute in constant time the product of the $q_l$, say $Q$.
Consider an inverter $i$ with $i =\inv(\input_i, \out_i, t_i, B_i)$, where $B_i =\frac{p_l}{q_l}$. 
We will replace inverter $i$ with $p_l\prod_{j\neq l} q_j$ inverters of the form $\inv(\input_i, \out_i, \frac{t_i}{p_l\prod_{j\neq l} q_j}, \frac{1}{Q})$.
As $p_l\prod_{j\neq l} q_j$ is a constant, this reduction can happen in time polynomial in the size of the instance.

\begin{lemma}
    The instances in this new reduction satisfy \Cref{invariant:all-goods-are-inputs-outputs,invariant:anti-endowment-is-t,invariant:bound-on-bi-over-ti,invariant:bounded-budget-for-agents-interested-in-good,invariant:constant-degree,invariant:constant-number-of-buyers-in-a-gate,invariant:lower-bound-on-agent-budgets}.
\end{lemma}
\begin{proof}
    We can see that most invariants are maintained by inspection.
    The key point is that for a fixed $\varepsilon< 1/3$, each agent is split into constantly many smaller ones. As such, the minimum budget $B_{\min}^\varepsilon$ in the new instances is a constant fraction of that in the instances constructed in \Cref{section:gates}.
    Similarly, the number of agents a good is an input or an output for, $D_\varepsilon$, and the number of agents in a NAND or PURIFY gate, $K_\varepsilon$, are multiplied by a constant.
\end{proof}

These invariants permit us to use \Cref{lemma:generalised-upper-and-lower-bounds} freely.
As this is used in almost all proofs of \Cref{section:gates}, most of the work is already done.
We do not use \Cref{lemma:generalised-upper-and-lower-bounds} directly in \Cref{lemma:purify-inv-0} to prove that if $\pin \leq L$ then $\paux \geq H/2$. 
The only other place we do not use \Cref{lemma:generalised-upper-and-lower-bounds} is in \Cref{lemma:purify-unamp-bounds} to prove that if $\paux \leq \frac{H}{4}$ then $p_{\unamp_2} \geq \frac{H}{8}$. Both results can be easily recovered in this setting.

\begin{lemma}
    Fix $\varepsilon < 1/3$. Then there exist a lower bound on $a$ and a positive upper bound on $\dm$ such that for any $(\varepsilon, \dm)$-CE of a constructed CEEI market and any PURIFY$(\input, \out_1, \out_2)$ gate that is not $F$-faulty:
    \begin{itemize}
        \item If $\pin \leq L$ then $\paux \geq \frac{H}{2}$.
    \end{itemize}
    These bounds are jointly satisfiable with all other inequalities.
\end{lemma}
\begin{proof}
    Suppose that $\inv_0$ is split into $h$ smaller inverters $\inv_0^1,\ldots, \inv_0^h$.
    For every $i$, we have that $\inv_0^i = \inv(\input, \aux, \frac{t}{h}, \frac{tH}{h})$. 
    Let $z_\aux^i$ be the amount of money inverter $\inv_0^i$ spends on good $\aux$.
    We can apply \Cref{lemma:lower-bound-on-output-good-spend} on each $\inv_0^i$ to deduce that the amount of money spent on $\aux$ by $\inv_0^i$ is at least $tH/h - t/h \pin -\dm(tH/h + a \cdot \frac{t}{h} \cdot \paux)$.
    Let $z_\aux$ be the total amount of money spent on $\aux$ by agents $\inv_0^1, \ldots, \inv_0^h$.
    By summing up the lower bound, $z_\aux$ is at least $tH - t \pin - \dm(tH + a \cdot \paux)$ where we used that $t \leq 1$.
    As $\pin \leq L$, we can deduce that $z_\aux \geq tH - tL - \dm(tH + a\paux)$.
    This is exactly the premise of \Cref{lemma:purify-inv-0}, and we can argue identically that $\pin \leq L$ implies $\paux \geq \frac{H}{2}$.
\end{proof}

\begin{lemma}
    Fix $\varepsilon < 1/3$. Then, there exists a lower bound on $a$ and a positive upper bound on $\dm$ such that, for any $(\varepsilon,\dm)$-CE of a constructed CEEI market and any PURIFY gate that is not $F$-faulty, the following hold:
    \begin{itemize}
        \item If $\paux \leq \frac{H}{4}$ then $p_{\unamp_2} \geq \frac{H}{8}$.
    \end{itemize}
    The bounds on $a$ and $\dm$ are jointly satisfiable with all other bounds.
\end{lemma}

\begin{proof}
    Suppose that $\paux \leq \frac{H}{4}$ and suppose for a contradiction that $p_{\unamp_2} < \frac{H}{8}$.
    Suppose that inverter $\inv_2$ is split into $h$ copies $\inv_2^1, \ldots, \inv_2^h$..
    For every $i$, we have that  $\inv_2^i = \inv(\aux, \unamp_2, \frac{t_2}{h}, \frac{t_2}{2h}H)$.
    We can directly apply \Cref{lemma:lower-bound-on-output-good-spend} for each $\inv_2^i$ to deduce that each agent spends on ${\unamp_2}$ at least:
    \begin{align*}
        \frac{t_2}{2h}H - \frac{t_2}{h}\paux -\dm\left(\frac{t_2}{2h}H + a\cdot \frac{t_2}{h} p_{\unamp_2}\right) &> \frac{1}{h}\left(\frac{1}{6}H - \frac{1}{3}\frac{H}{4} -\dm H\left(\frac{1}{6}+a\frac{1}{8}\right)\right)\\
        &= \frac{1}{h}\left(\frac{1}{12}H - \dm H\left(\frac{1}{6}+a\frac{1}{8}\right)\right).
    \end{align*}
    Summing accross the $h$ agents, we arrive at the bound that we showed in \Cref{lemma:purify-unamp-bounds}: that the amount of money spent on $\unamp_2$ by agents $\inv_2^1, \ldots, \inv_2^h$ is at least $\frac{1}{12}H - \dm H\left(\frac{1}{6}+a\frac{1}{8}\right)$.

    In our new construction, the first inverter of the AMPLIFY gate has been split into $m$ copies of the form $\inv(\unamp_2, g_1, \frac{t}{m}, \frac{\gamma tH}{m})$, where $g_1$ is the first auxiliary good in the AMPLIFY gate.
    The total budget of agents for whom $\unamp_2$ is an input is $\gamma tH$ and so we can apply \Cref{lemma:lower-and-upper-bound-on-input-good-spend}.
    Then, the first agents in the AMPLIFY gate spend at least $\frac{2}{3}p_{\unamp_2} - \frac{9m}{a} - 2\dm \gamma tH$ units of money on $\unamp_2$.
    By \Cref{invariant:constant-degree}, $m \leq D_\varepsilon$.
    As $p_{\unamp_2}$ must $\varepsilon$-clear:
    \begin{align*}
        p_{\unamp_2} &> \frac{\frac{H}{12} - \dm H\left(\frac{1}{6} + \frac{a}{8} \right) + \frac{2}{3}p_{\unamp_2} - \frac{9}{a}D_\varepsilon - 2 \dm \gamma tH}{1+\varepsilon}.
    \end{align*}

    This bound is almost identical with that in \Cref{lemma:purify-unamp-bounds}.
    The difference is that the term $9/a$ is multiplied by $D_\varepsilon$ in this bound.
    By the similar manipulations, we arrive at a modified version of \Cref{ineq:bound-on-a3}:

    \begingroup

    \crefalias{equation}{inequality}
    \begin{equation}  
    \boxed{
        a\geq \frac{96\cdot D_\varepsilon}{1/3-\varepsilon}.
    }
    \end{equation}
    \endgroup
    For a fixed $\varepsilon < 1/3$ this is a well-defined constant lower bound on $a$ that is jointly satisfiable with all other inequalities.
\end{proof}

The rest of the proofs in \Cref{section:gates} still apply for this reduction and as such, we have proven \Cref{theorem:ppad-hardness-of-approximate-ceei}.

\section{Discussion}

We have proven that for every $\varepsilon < 1/3$ computing an $(\varepsilon, 0)$-CE is \PPAD-hard.
Assuming the PCP for \PPAD{} conjecture we further showed that for every $\varepsilon < 1/3$, there is a constant $\dm >0$ such that computing a $(\varepsilon, \dm)$-CE is \PPAD-hard.
These hardness results hold even if all utilities are separable linear capped and all agents have equal budgets, i.e., in the CEEI setting.

It is very natural to consider if hardness can be extended for $\varepsilon \geq 1/3$.
Doing so would require a departure from the inverter architecture.
For the reduction to work, at the minimum, inverters should act as NOT gates.
Consider goods $g_0, g_1, g_2$ connected by inverters $\inv_1 = \inv(g_0, g_1, t, B), \inv_2 = \inv(g_1, g_2, t, B)$. 
If the price of good $g_0$ is low, say very close to 0, then an inverter may spend her entire budget $B$ on the output good $g_1$.
Inverter $\inv_2$ may purchase at most $t$ units of her input good $g_1$ and good $g_1$ must $\varepsilon$-clear.
To guarantee that the price of good $g_1$ is at least $H$ we need that:
\begin{equation*}
    \boxed{
        \frac{B}{1-t+\varepsilon} \geq H.
    }
\end{equation*}

Conversely, if the price of good $g_0$  is high, to guarantee that the price of good $g_1$ is low, we require that $\inv_1$ must purchase some of good $g_1$. To do so, we need that $t+\varepsilon < 1$.
However, the budget of agent $\inv_1$ must be almost exhausted when the price of $g_0$ is at least $H$. To achieve this, we need $B \leq tH$.
Combining these inequalities we conclude that:

\begin{equation*}
    \boxed{
    \frac{1+\varepsilon}{2} \leq t < 1 - \varepsilon.
    }
\end{equation*}
This inequality becomes infeasible for $\varepsilon \geq 1/3$.
Further, the unique value for $t$ that is feasible for every $\varepsilon < 1/3$ is $t = 2/3$, which we use in this reduction.
Hence, further improvements in the hardness of approximation are unlikely to come from the inverter architecture.
\newpage

\bibliographystyle{alpha-1800s}
\bibliography{bib}

@article{deligkas2022pure,
  author       = {Argyrios Deligkas and
                  John Fearnley and
                  Alexandros Hollender and
                  Themistoklis Melissourgos},
  title        = {Pure-Circuit: Tight Inapproximability for {PPAD}},
  journal      = {Journal of the ACM},
  volume       = {71},
  number       = {5},
  pages        = {31:1--31:48},
  year         = {2024},
  doi          = {10.1145/3678166},
}

@inproceedings{deligkas2026fisher,
  title={Fisher Markets with Approximately Optimal Bundles and the Need for a PCP Theorem for PPAD},
  author={Deligkas, Argyrios and Fearnley, John and Hollender, Alexandros and Melissourgos, Themistoklis},
  booktitle={Proceedings of the 58th Annual ACM Symposium on Theory of Computing},
  pages={1049--1060},
  year={2026}
}

@inproceedings{babichenko2016can,
  title={Can almost everybody be almost happy?},
  author={Babichenko, Yakov and Papadimitriou, Christos and Rubinstein, Aviad},
  booktitle={Proceedings of the 2016 ACM Conference on Innovations in Theoretical Computer Science},
  pages={1--9},
  year={2016}
}

@article{GargTV26,
  author       = {Jugal Garg and Yixin Tao and L{\'{a}}szl{\'{o}} A. V{\'{e}}gh},
  title        = {Approximating competitive equilibrium by {Nash} welfare},
  journal      = {Games and Economic Behavior},
  volume       = {158},
  pages        = {142--166},
  year         = {2026},
  doi          = {10.1016/J.GEB.2026.03.004}
}

@phdthesis{fisherMarkets,
  author  = "Irving Fisher",
  title   = "Mathematical Investigations in the Theory of Value and Prices",
  school  = "Yale",
  year    = "1891"
}

@book{walras,
  author = {L\'eon Walras},
  title = {El\'ements d’\'economie politique pure, ou th\'eorie de la richesse social},
  year = {1874}
}

@article{arrow2024existence,
 ISSN = {00129682, 14680262},
 URL = {http://www.jstor.org/stable/1907353},
 author = {Kenneth J. Arrow and Gerard Debreu},
 journal = {Econometrica},
 number = {3},
 pages = {265--290},
 publisher = {[Wiley, Econometric Society]},
 title = {Existence of an Equilibrium for a Competitive Economy},
 urldate = {2025-11-11},
 volume = {22},
 year = {1954}
}

@article{eisenberg1959consensus,
  title={Consensus of subjective probabilities: The pari-mutuel method},
  author={Eisenberg, Edmund and Gale, David},
  journal={The Annals of Mathematical Statistics},
  volume={30},
  number={1},
  pages={165--168},
  year={1959},
  publisher={JSTOR}
}

@article{10.1145/1970392.1970394,
author = {Vazirani, Vijay V. and Yannakakis, Mihalis},
title = {Market equilibrium under separable, piecewise-linear, concave utilities},
year = {2011},
volume = {58},
number = {3},
doi = {10.1145/1970392.1970394},
journal = {Journal of the ACM},
articleno = {10},
numpages = {25},
}

@inproceedings{10.1007/978-3-642-10631-6_66,
author = {Chen, Xi and Teng, Shang-Hua},
title = {Spending Is Not Easier Than Trading: On the Computational Equivalence of Fisher and Arrow-Debreu Equilibria},
year = {2009},
doi = {10.1007/978-3-642-10631-6_66},
booktitle = {Proceedings of the 20th International Symposium on Algorithms and Computation},
pages = {647–656},
numpages = {10},
}

@inproceedings{constantFisher,
author = {Deligkas, Argyrios and Fearnley, John and Hollender, Alexandros and Melissourgos, Themistoklis},
title = {Constant Inapproximability for Fisher Markets},
year = {2024},
doi = {10.1145/3670865.3673533},
booktitle = {Proceedings of the 25th ACM Conference on Economics and Computation},
pages = {13–39},
numpages = {27},
}

@misc{OAI:The-PCP-for-PPAD-conjecture-a-quasilinear-reduction-September-25-2026,
  author = {{OpenAI}},
  title = {{The PCP-for-PPAD conjecture: a quasilinear reduction}},
  howpublished = {OpenAI Math Release preprint
                  \href{https://github.com/openai/math/blob/main/preprints/The-PCP-for-PPAD-conjecture-a-quasilinear-reduction-September-25-2026/paper.pdf}{OAI:The-PCP-for-PPAD-conjecture-a-quasilinear-reduction-September-25-2026}},
  year = {2026}
}

@article{Devanur2008-market_equilibrium,
  title={Market equilibrium via a primal--dual algorithm for a convex program},
  author={Devanur, Nikhil R. and Papadimitriou, Christos H. and Saberi, Amin and Vazirani, Vijay V.},
  journal={Journal of the ACM},
  volume={55},
  number={5},
  pages={1--18},
  year={2008},
}

@inproceedings{orlin2010improved,
  title={Improved algorithms for computing {F}isher's market clearing prices},
  author={Orlin, James B.},
  booktitle={Proceedings of the forty-second ACM symposium on Theory of computing},
  pages={291--300},
  year={2010}
}

@inproceedings{vegh2012strongly,
  title={Strongly polynomial algorithm for a class of minimum-cost flow problems with separable convex objectives},
  author={V{\'e}gh, L{\'a}szl{\'o} A},
  booktitle={Proceedings of the forty-fourth annual ACM symposium on Theory of computing},
  pages={27--40},
  year={2012}
}

@inproceedings{garg2022approximating,
  title={Approximating Equilibrium under Constrained Piecewise Linear Concave Utilities with Applications to Matching Markets},
  author={Garg, Jugal and Tao, Yixin and V{\'e}gh, L{\'a}szl{\'o} A},
  booktitle={Proceedings of the 2022 Annual ACM-SIAM Symposium on Discrete Algorithms (SODA)},
  pages={2269--2284},
  year={2022},
}

@article{jain2007polynomial,
  title={A polynomial time algorithm for computing an {A}rrow--{D}ebreu market equilibrium for linear utilities},
  author={Jain, Kamal},
  journal={SIAM Journal on Computing},
  volume={37},
  number={1},
  pages={303--318},
  year={2007},
  publisher={SIAM}
}

@inproceedings{devanur2008market,
  title={Market equilibria in polynomial time for fixed number of goods or agents},
  author={Devanur, Nikhil R and Kannan, Ravi},
  booktitle={2008 49th Annual IEEE Symposium on Foundations of Computer Science},
  pages={45--53},
  year={2008},
  organization={IEEE}
}

@Misc{LiuMTYZ26-linear-chores,
  author       = {Liu, Qian and Ma, Shinuo and Tao, Yixin and Yang, Minji and Zheng, Weiqiang},
  title        = {Competitive Equilibrium for Linear Chores is {CLS}-complete},
  year         = {2026},
  howpublished = {arXiv preprint arXiv:2611.06589},
  doi          = {10.48550/arXiv.2611.06589},
}

@Misc{KroerMN26-chores,
  author       = {Kroer, Christian and Mehta, Ruta and Nan, Tianlong},
  title        = {The Complexity of Computing a Competitive Equilibrium in {Fisher} Markets with Chores},
  year         = {2026},
  howpublished = {arXiv preprint arXiv:2611.11556},
  doi          = {10.48550/arXiv.2611.11556},
}

@Article{IoannidisKV26-clearing,
  author  = {Ioannidis, Stavros D. and de Keijzer, Bart and Ventre, Carmine},
  journal = {Information and Computation},
  title   = {Clearing Financial Networks with Derivatives: From Intractability to Algorithms},
  year    = {2026},
  pages   = {105480},
  volume  = {312},
  doi     = {10.1016/j.ic.2026.105480},
}

@Article{FilosRatsikasGHK26-discrete-FPA,
  author  = {Filos-Ratsikas, Aris and Giannakopoulos, Yiannis and Hollender, Alexandros and Kokkalis, Charalampos},
  journal = {SIAM Journal on Computing},
  title   = {On the Computation of Equilibria in Discrete First-Price Auctions},
  year    = {2026},
  number  = {5},
  pages   = {851--902},
  volume  = {55},
  doi     = {10.1137/24M1708061},
}

@InProceedings{DohnHK26-clearing,
  author    = {Dohn, Simon and Hansen, Kristoffer Arnsfelt and Klinkby, Asger},
  booktitle = {Proceedings of the 18th International Symposium on Algorithmic Game Theory (SAGT)},
  title     = {Improved Hardness Results for the Clearing Problem in Financial Networks with Credit Default Swaps},
  year      = {2026},
  pages     = {81--98},
  doi       = {10.1007/978-3-032-03639-1_5},
}

@InProceedings{ChenL26-pacing,
  author    = {Chen, Xi and Li, Yuhao},
  booktitle = {Proceedings of the 21st International Conference on Web and Internet Economics (WINE)},
  title     = {Constant Inapproximability of Pacing Equilibria in Second-Price Auctions},
  year      = {2026},
  pages     = {294--306},
  doi       = {10.1007/978-3-032-18660-7_15},
}

@InProceedings{HansenN26-stochastic,
  author    = {Hansen, Kristoffer Arnsfelt and Nie, Xinhao},
  booktitle = {Proceedings of the 21st International Conference on Web and Internet Economics (WINE)},
  title     = {On the Complexity of Stationary {Nash} Equilibria in Discounted Perfect Information Stochastic Games},
  year      = {2026},
  pages     = {374--391},
  doi       = {10.1007/978-3-032-18660-7_20},
}

@InProceedings{BernasconiC26-min-max,
  author    = {Bernasconi, Martino and Castiglioni, Matteo},
  booktitle = {Proceedings of the 58th Annual ACM Symposium on Theory of Computing (STOC)},
  title     = {The Complexity of Min-Max Optimization with Product Constraints},
  year      = {2026},
  pages     = {489--499},
  doi       = {10.1145/3798129.3800767},
}

@Misc{FarinaKPP26-markov-CCE,
  author       = {Farina, Gabriele and Kontogiannis, Andreas and Panageas, Ioannis and Pollatos, Vasilis},
  title        = {The Complexity of Computing Coarse Correlated Equilibria in {Markov} Games with a Single Controller},
  year         = {2026},
  howpublished = {arXiv preprint arXiv:2607.10897},
  doi          = {10.48550/arXiv.2607.10897},
}

@InProceedings{Rubinstein16-two-player,
  author    = {Rubinstein, Aviad},
  booktitle = {Proceedings of the 57th IEEE Symposium on Foundations of Computer Science (FOCS)},
  title     = {Settling the Complexity of Computing Approximate Two-Player {N}ash Equilibria},
  year      = {2016},
  pages     = {258--265},
  doi       = {10.1109/focs.2016.35},
}

@article{park2023multi,
  title={Multi-player zero-sum {M}arkov games with networked separable interactions},
  author={Park, Chanwoo and Zhang, Kaiqing and Ozdaglar, Asuman},
  journal={Advances in Neural Information Processing Systems},
  volume={36},
  pages={37354--37369},
  year={2023}
}

@inproceedings{daskalakis2023complexity,
  title={The complexity of {M}arkov equilibrium in stochastic games},
  author={Daskalakis, Constantinos and Golowich, Noah and Zhang, Kaiqing},
  booktitle={The Thirty Sixth Annual Conference on Learning Theory},
  pages={4180--4234},
  year={2023},
  organization={PMLR}
}

@article{BravermanLXZ26-hylland-PCP,
  title={Hardness of Approximate {Hylland}-{Zeckhauser} Equilibria},
  author={Braverman, Mark and Liu, Jingyi and Xue, Eric and Zhou, Chenghan},
  journal={arXiv preprint arXiv:2606.00951},
  year={2026}
}

\end{document}